\documentclass[
reprint,
superscriptaddress,
amsmath,amssymb,
aps,
pra,
floatfix,
]{revtex4-2}

\usepackage{braket}
\usepackage{graphicx}
\usepackage{dcolumn}

\usepackage[colorlinks=true,
      linkcolor=blue,
      citecolor=blue,
      urlcolor=blue]{hyperref}

\begin{document}

\title{Preparation-Time-Limited Quantum Metrology with Nonlocal Interrogation}

\author{Li Rao}
\affiliation{State Key Laboratory of Low Dimensional Quantum Physics,
Department of Physics, Tsinghua University, Beijing, 100084, China}
\affiliation{Frontier Science Center for Quantum Information, Beijing 100184, China}

\author{Dong E. Liu}
\email[Corresponding to: ]{dongeliu@mail.tsinghua.edu.cn}
\affiliation{State Key Laboratory of Low Dimensional Quantum Physics,
Department of Physics, Tsinghua University, Beijing, 100084, China}
\affiliation{Frontier Science Center for Quantum Information, Beijing 100184, China}
\affiliation{
Beijing Academy of Quantum Information Sciences, Beijing 100193, China
}
\affiliation{Hefei National Laboratory, Hefei 230088, China}

\date{\today}

\begin{abstract}

The precision of quantum parameter estimation can be fundamentally limited by the time required to prepare the metrological resource state. In this work, we extend the preparation-time-limited metrology framework from local interrogation to programmable nonlocal two-body interrogation operators. For states prepared from product inputs under long-range interactions, we combine Lieb--Robinson bounds with weighted correlation counting to derive a general upper bound on the growth of the quantum Fisher information (QFI) and on the corresponding metrological enhancement exponent, and apply it to power-law and spatially truncated probe families on a $D$-dimensional lattice. For spatially regular probes, this common bound separates the generator's spectral width from the correlation-spreading constraints imposed by state preparation. At fixed microscopic coupling strength (the bare-probe convention), sufficiently nonlocal probes relax the local-probe bounds because the generator's spectral width grows superextensively; holding the maximum per-site coupling weight fixed restores the local-probe bounds on the leading exponent. Exact numerical calculations for a one-dimensional Ising chain confirm that sufficiently extended bare probes can yield larger finite-time QFI and larger fitted exponents of the time-normalized QFI than the local probe, whereas fixing the per-site coupling weight removes this exponent improvement. Finally, we illustrate a physical calibration setting---braided superconducting giant atoms coupled to a bidirectional waveguide---whose two-body exchange generator achieves superextensive spectral-width scaling at fixed local port coupling within an explicitly quantified finite-size Markovian window.

\end{abstract}

\maketitle

\section{Introduction}\label{sec:intro}

Quantum metrology exploits quantum resources, such as entanglement and squeezing, to enhance the precision of parameter estimation beyond the limits of classical statistics~\cite{giovannetti2011, toth2014,pezze2018,huang2024,dowling2015}. 
In the standard paradigm, the precision of estimating a parameter $\theta$, encoded via an interrogation Hamiltonian, is fundamentally governed by the quantum Cram\'er--Rao bound (QCRB), $\delta\theta \ge 1/\sqrt{\nu \mathcal{I}_Q}$, where $\mathcal{I}_Q$ is the quantum Fisher information (QFI) and $\nu$ is the number of independent repetitions~\cite{helstrom1969,braunstein1994,paris2009}. 
Ideally, utilizing entangled states like the Greenberger--Horne--Zeilinger (GHZ) state~\cite{greenberger1989} can boost the precision scaling from the standard quantum limit (SQL, $1/\sqrt{N}$) to the Heisenberg limit (HL, $1/N$) for a system of $N$ probes~\cite{pezze2018,boixo2007,giovannetti2004}.

However, in realistic many-body systems, these metrological resource states must be dynamically generated from product inputs via physical interactions. Accounting for this state-preparation overhead is essential when evaluating precision scaling at fixed total experimental time~\cite{chu2023,dooley2016,hayes2018,puig2025,sarkar2025,hradil2026}. In particular, Ref.~\cite{chu2023} established a ``strong quantum metrological limit'' by combining Lieb--Robinson (LR) bounds~\cite{lieb1972,hastings2010,bravyi2006,chen2023} with preparation-time accounting: because correlations spread within an effective light cone set by the locality of the preparation dynamics, preparing a useful entangled state generally requires a preparation time that grows with $N$, reducing the number of repetitions within a fixed total time. For standard local interrogation ($H_S=\sum_i H_i$), the resulting precision scaling depends sensitively on the interaction range of the preparation Hamiltonian, and one-dimensional short-range dynamics cannot surpass the SQL~\cite{chu2023}. A useful complementary perspective is provided by Ref.~\cite{shi2024}, which considers a different dynamic-sensing setting where entanglement generation and parameter encoding occur simultaneously under a many-body sensing Hamiltonian. There, local or short-range protocols likewise remain confined to SQL, while nonlocal or long-range interactions are identified as essential resources for going beyond it.

Here we extend the framework of Ref.~\cite{chu2023} by introducing nonlocality into the interrogation generator itself while keeping state preparation and parameter encoding as separate stages (in contrast to the simultaneous sensing dynamics of Ref.~\cite{shi2024}). Going beyond linear local generators is familiar from interaction-based quantum metrology~\cite{luis2004,gross2010,napolitano2011}, where collective nonlinear operators such as $H_S=(\sum_i H_i)^k$ ($k\ge 2$) yield QFI scaling up to $N^{2k}$ for entangled states and $N^{2k-1}$ for suitably chosen product states~\cite{boixo2007,napolitano2011,rams2018,beau2017,pezze2018}. Interpreting such scaling, however, depends directly on the probe-resource convention: holding the microscopic coupling strength fixed versus normalizing the generator to fix the per-site coupling weight can yield different QFI scaling with $N$. Starting from the quadratic case, we consider programmable nonlocal two-body interrogation operators~\cite{blatt2012,saffman2010,moses2017} with spatially dependent couplings and ask how their coupling geometry and normalization convention modify the preparation-time-limited precision bounds under the same preparation dynamics.

Specifically, we study two families of nonlocal two-body probes on a $D$-dimensional lattice: (i) power-law couplings decaying as $1/r^{\eta}$, and (ii) spatially truncated couplings with cutoff range $R_0$. These spatial profiles are motivated by engineered two-body interactions in programmable platforms such as trapped ions~\cite{blatt2012,monroe2013,britton2012,richerme2014,jurcevic2014,zhang2017,marciniak2022}, Rydberg atom arrays and Rydberg-dressed neutral-atom systems~\cite{saffman2010,guardado2018,bernien2017,browaeys2020,scholl2021,bornet2023,eckner2023,hines2023,ebadi2021,bluvstein2022}, polar molecules~\cite{moses2017}, and solid-state spin ensembles~\cite{choi2017,zheng2022}.

Our main analytical result is a common weighted bound on QFI growth that combines the causal constraints of state preparation with the spatial structure and strength of the interrogation couplings. For both probe families, the resulting upper bounds on the preparation-time-limited metrological enhancement exponent $\Delta$ separate correlation spreading during preparation from the coupling-weight scale of the generator. Under a bare-probe convention with fixed microscopic coupling strength, sufficiently extended probes ($\eta<D$ or growing $R_0$) lift the upper bounds on $\Delta$ relative to local interrogation. We show that this lifting reflects the superextensive growth of the generator's spectral width; imposing a normalized probe-resource convention that fixes the maximum per-site coupling weight (or extensive total weight) removes the exponent lift and restores the local-probe scaling sector, as summarized in Sec.~\ref{sec:normalized_conventions} and derived in Appendix~\ref{app:proberesource}. Exact numerical simulations of a one-dimensional Ising chain complement these bounds by comparing local and nonlocal interrogation under identical preparation dynamics in both bare and normalized conventions. Finally, we illustrate a physical realization of a superextensive parameter generator via coupling-strength estimation in a braided giant-atom waveguide system~\cite{kockum2018,kannan2020}, with hardware and retardation constraints analyzed in Sec.~\ref{sec:discussion} and Appendix~\ref{app:giant_atoms}.

\section{Theoretical Framework}\label{sec:theoreticalframework}

\subsection{Quantum Fisher information and dynamics}\label{sec:qfidynamics}

We consider the standard parameter-estimation problem in which a parameter $\theta$ is encoded into a quantum state $\rho$ through the unitary transformation
\begin{equation}
U_\theta=e^{-i\theta H_S},
\end{equation}
where $H_S$ is the interrogation Hamiltonian. The encoded state is then
\begin{equation}
\rho_\theta=U_\theta \rho\, U_\theta^\dagger .
\end{equation}
To estimate $\theta$, one performs a generalized quantum measurement described by a positive-operator-valued measure (POVM) $\{\Pi_\xi\}$, with outcome label $\xi$, from which an estimator $\hat\theta(\xi)$ is constructed.

For any unbiased estimator, the achievable precision is bounded by the QCRB. For $\nu$ independent repetitions,
\begin{equation}
\delta\theta \ge \frac{1}{\sqrt{\nu\,\mathcal{I}_Q[\rho,H_S]}},
\label{eq:qcrb}
\end{equation}
where $\mathcal{I}_Q$ denotes the QFI. For a general mixed state $\rho=\sum_a \lambda_a \ket{a}\bra{a}$, the QFI generated by $H_S$ is
\begin{equation}
\mathcal{I}_Q[\rho,H_S]
=
2\sum_{\substack{a,b\\ \lambda_a+\lambda_b>0}}
\frac{(\lambda_a-\lambda_b)^2}{\lambda_a+\lambda_b}
|\braket{ a|H_S|b}|^2 .
\label{eq:qfi_general}
\end{equation}

For later use, we also recall the spectral-width bound
\begin{equation}
\mathcal{I}_Q[\rho,H_S]\le \mathcal{I}_Q^{\max}[H_S] = \|H_S\|_s^2,
\label{eq:spectral_width_bound}
\end{equation}
where $\|H_S\|_s=\lambda_{\max}(H_S)-\lambda_{\min}(H_S)$ is the spectral width of the interrogation Hamiltonian~\cite{giovannetti2006,boixo2007}. This bound will provide the second ingredient in the scaling analysis below.

In our setting, the metrological resource state is not assumed a priori, but is generated dynamically from an initial product state $\sigma=\bigotimes_i \sigma_i$ under a preparation Hamiltonian $H_e$ for a time $t$:
\begin{equation}
\rho(t)=e^{-iH_e t}\sigma\, e^{iH_e t}.
\end{equation}
To analyze the growth of the QFI, we use the same representation as in Ref.~\cite{chu2023},
\begin{align}
\mathcal{I}_Q[\rho(t),H_S]
&=2c_{\mathrm{WY}}(\rho(t),H_S)\nonumber\\
&\quad\times\mathrm{Tr}\!\left([H_S(t),\sqrt{\sigma}]^\dagger[H_S(t),\sqrt{\sigma}]\right),
\label{eq:WY_representation}
\end{align}
where
\begin{equation}
H_S(t)=e^{iH_e t}H_S e^{-iH_e t}
\end{equation}
is the Heisenberg-evolved interrogation operator. The factor $c_{\mathrm{WY}}(\rho(t),H_S)\in[1,2]$ satisfies $\mathcal{I}_Q =4c_{\mathrm{WY}}\,\mathcal{I}_{\mathrm{WY}}$, as implied by the two-sided inequality between the QFI and the Wigner--Yanase skew information $\mathcal{I}_{\mathrm{WY}}$~\cite{luo2003,luo2004,gibilisco2009}. Thus it may depend on the state and on the evolved generator. This representation is convenient because it connects the growth of the QFI directly to operator spreading under the preparation dynamics.

\subsection{Lieb--Robinson bounds and effective light cones}\label{sec:lrb_lightcone}

The resource state is prepared on a regular $D$-dimensional lattice $\Lambda$ with a fixed finite-dimensional local Hilbert space at each site, where $d_{ij}$ denotes the distance between sites $i$ and $j$ in lattice units, the linear size is $L=\Theta(N^{1/D})$, and a shell of radius $r$ contains $O(r^{D-1})$ sites. We assume two-body preparation dynamics,

\begin{equation}
  H_e = \frac{1}{\mathcal{N}_{\alpha, N}} \sum_{i < j} \frac{1}{d_{ij}^{\alpha}} A_i \otimes B_j,
\end{equation}
where $A_i$ and $B_j$ are Hermitian local operators with norms bounded independently of $N$, and $\alpha$ is the power-law decay exponent controlling the locality class of the preparation dynamics. 

To keep the preparation Hamiltonian extensive in the thermodynamic limit, we introduce the Kac normalization~\cite{kac1963,defenu2023}
\begin{equation}
\mathcal N_{\alpha,N}
=
\max_{i\in\Lambda}\sum_{j\in\Lambda,\,j\neq i} d_{ij}^{-\alpha},
\label{eq:kac_norm}
\end{equation}
where $\mathcal{N}_{\alpha,N}=\Theta(N^{1-\alpha/D})$ for $\alpha<D$, grows logarithmically at the marginal point $\alpha=D$, and approaches a constant for $\alpha>D$~\cite{kac1963,defenu2023}. Here the Kac normalization should be understood as a thermodynamic scaling prescription for the preparation Hamiltonian. Its role is to keep the preparation Hamiltonian extensive so that comparisons between different locality classes are not obscured by non-extensive energy scaling. It does not by itself fix the resource convention for the interrogation stage.

Let $O_i$ be a local operator initially supported on site $i$. Under the preparation dynamics, its Heisenberg-evolved form
\begin{equation}
O_i(t)=e^{iH_e t}O_i e^{-iH_e t}
\end{equation}
remains approximately confined within an effective causal region of radius $R_L(t)$, as quantified by generalized LR bounds. More precisely, if $i[R]:=\{j\in\Lambda\,|\, d_{ij}\le R\}$ denotes the ball of radius $R$ around site $i$, then for $R\gtrsim R_L(t)$ one may approximate $O_i(t)$ by an operator supported on $i[R]$, denoted $O_i(t,i[R])$, with an error suppressed according to the corresponding generalized LR bound~\cite{hastings2004}. The notations $A \lesssim B$ and $A \gtrsim B$ indicate $A \le c B$ and $A \ge c B$, respectively, for some positive constant $c$ independent of $N$ and $t$. Schematically,
\begin{equation}
O_i(t)\approx O_i(t,i[R]), \qquad R\gtrsim R_L(t).
\label{eq:quasilocal_approx}
\end{equation}
The full truncation remainder, including its accumulation over the probe terms, is retained in Appendix~\ref{app:DerivDetails}.

For the QFI estimates below, we use the following effective light-cone scales for $\alpha>2D$~\cite{hastings2006,foss2015,tran2019,kuwahara2020,tran2021,tran2021_2,else2020}.
With distances measured in lattice units and time in a fixed, $N$-independent microscopic unit, we take
\begin{equation}
R_L(t)\sim
\begin{cases}
1+t, & \alpha>2D+1,\\
(1+t)^{1/\xi}, & 2D<\alpha\le 2D+1,
\end{cases}
\label{eq:lightcone_scaling}
\end{equation}
where $\xi=\alpha-2D-\delta>0$ and $\delta$ is any sufficiently small positive constant. The constant term in $1+t$ retains the on-site contribution to the lattice-volume estimate at short times without changing the long-time scaling. The endpoint $\alpha=2D+1$ is included through the second branch with an arbitrarily small positive $\delta$. 
For $D<\alpha\le2D$, LR bounds yield an exponentially expanding effective light cone~\cite{hastings2006}. For $\alpha\le D$, the quasi-locality is broken and correlations can propagate almost instantaneously across the system~\cite{richerme2014,jurcevic2014,eisert2013,hauke2013}. However, in both regimes, the leading system-size bounds considered below can be obtained directly from the spectral-width bounds without using a light-cone volume estimate.

\subsection{Preparation-time-limited metrological enhancement exponent}\label{sec:metroenhanex}

Because LR bounds constrain how rapidly correlations can spread across the lattice, the preparation time $t_p$ required to generate a suitable entangled resource state from a product input via short-range (or quasi-short-range) few-body interactions generally grows with the system size $N$~\cite{bravyi2006}. For a fixed total experimental duration $t_{\mathrm{tot}}$, this growing preparation overhead reduces the number of repetitions that can be performed.

We consider an experimental cycle consisting of state preparation, parameter encoding, and measurement. In many settings, encoding and measurement can be implemented in parallel across the system, so their durations remain $O(1)$ in $N$, whereas the preparation time grows with $N$. We therefore focus on the large-system regime in which the cycle time is dominated by the preparation time $t_p$, giving $\nu \approx t_{\mathrm{tot}}/t_p$. This preparation-time scaling description is meaningful for an effective preparation cost $t_p=\Omega(1)$ in microscopic time units; if $t_p=o(1)$, the neglected $O(1)$ encoding and measurement times would dominate the cycle time.

Substituting this into Eq.~\eqref{eq:qcrb}, one finds that the relevant preparation-time-aware figure of merit is the time-normalized QFI, in analogy to fixed-total-time metrology normalized by interrogation time~\cite{huelga1997,maccone2013,montenegro2025}, which is here governed by the preparation time $t_p$~\cite{chu2023,dooley2016},
\begin{equation}
\frac{\mathcal{I}_Q}{t_p},
\end{equation}
since the ultimate precision scales as
\begin{equation}
\delta\theta \gtrsim \frac{1}{\sqrt{t_{\mathrm{tot}}\mathcal{I}_Q/t_p}}.
\end{equation}

To characterize the corresponding system-size dependence, we adopt the metrological enhancement exponent introduced in Ref.~\cite{chu2023},
\begin{equation}
\Delta
:=
\log_N\!\left(\frac{\mathcal{I}_Q}{N t_p}\right).
\label{eq:Delta_definition}
\end{equation}
Equivalently, $\mathcal{I}_Q/t_p =N^{1+\Delta}$, so that at fixed $t_{\mathrm{tot}}$ the preparation-time-limited precision scales as
\begin{equation}
\delta\theta \gtrsim N^{-(1+\Delta)/2}.
\end{equation}
Within this convention, in the large-$N$ asymptotic regime, $\Delta=0$ corresponds to SQL scaling and $\Delta=1$ to Heisenberg scaling. Values $\Delta>1$ lie above the local-generator Heisenberg benchmark. For nonlocal generators, such values do not by themselves imply a resource-independent violation of the Heisenberg limit, because the spectral width and total interrogation weight may scale superextensively. In the following sections, we use $\Delta$ to characterize preparation-time-limited precision scaling under different interrogation geometries and probe-resource conventions.

\section{Nonlocal interrogation dynamics}\label{sec:nlinterrodyna}

Building on the framework above, we consider programmable nonlocal two-body interrogation operators of the form
\begin{equation}
H_S=\sum_{i<j} g_{ij} H_i H_j ,
\label{eq:two_body_general}
\end{equation}
where $H_i$ and $H_j$ are Hermitian local operators acting on sites $i$ and $j$ with norms bounded independently of $N$, and the coupling matrix $g_{ij}$ specifies the spatial structure of the interrogation. We take $g_{ij}=g_{ji}\in\mathbb R$ and $g_{ii}=0$. This form allows us to treat both power-law and spatially truncated probe families on the same footing and to compare their QFI-growth bounds, as well as the corresponding preparation-time-limited metrological gain, with the local-probe baseline.

The two probe families admit a common bound in terms of their coupling weights. Define $w_i=\sum_{j\ne i}|g_{ij}|$,
$w=\max_i w_i$, and $W=\sum_{i<j}|g_{ij}|$, where $w_i$ is the per-site coupling weight at site $i$, $w$ is the maximum per-site coupling weight, and $W$ is the total coupling weight of the interrogation operator. For $\alpha>2D$, weighted correlation counting gives
\begin{equation}
\mathcal I_Q(t)\lesssim
\min\!\left\{
\|H_S\|_s^2,\,
WwR_L(t)^D
\right\},
\label{eq:weighted_probe_bound}
\end{equation}
where $R_L(t)$ is given in Eq.~\eqref{eq:lightcone_scaling}. The derivation is presented in Appendix~\ref{app:DerivDetails}. For spatially regular coupling profiles, $w=O(W/N)$. When the generator also satisfies $\|H_S\|_s=\Theta(W)$, Eq.~\eqref{eq:weighted_probe_bound} becomes
\begin{equation}
\mathcal I_Q(t)\lesssim
\|H_S\|_s^2
\min\!\left\{1,\frac{R_L(t)^D}{N}\right\}.
\label{eq:weighted_spectral_interpretation}
\end{equation}
This form separates the scale set by the interrogation generator from the restriction imposed by operator spreading during preparation. The following two subsections apply this bound to power-law and spatially truncated couplings.

\subsection{Power-law probe}\label{sec:powerlaw}

We first consider a power-law two-body interrogation operator, in which the coupling strength decays algebraically with distance. Such algebraic interactions arise naturally in programmable platforms with long-range couplings, including trapped ions~\cite{blatt2012}, polar molecules~\cite{moses2017}, and Rydberg atom arrays, where direct Rydberg excitation can generate power-law interactions with van der Waals $1/r^6$ or resonant dipolar $1/r^3$ tails~\cite{saffman2010,browaeys2020}. Abstracting from these platforms, we adopt a general power-law spatial profile to classify how algebraic decay modifies the QFI-growth bounds.

The coupling matrix is chosen as
\begin{equation}
g_{ij}=\frac{J}{d_{ij}^{\eta}}\qquad (i\ne j) ,
\label{eq:powerlaw_probe}
\end{equation}
where $\eta \ge 0 $ controls the spatial decay of the interrogation couplings. For the bare-probe bounds in Secs.~\ref{sec:nlinterrodyna} and~\ref{sec:bounds}, we take the interaction strength $J$ to be an $N$-independent constant, corresponding to the bare-probe convention in which the programmable nonlocal structure of the interrogation operator itself is treated as the metrological resource. One may alternatively incorporate into $J$ an additional system-size-dependent normalization factor, analogous in spirit to the Kac normalization used for the preparation Hamiltonian, which defines a different probe-resource convention and can modify the resulting exponent-level enhancement. We use the bare-probe choice for the main bounds, and summarize the corresponding normalized conventions in Sec.~\ref{sec:normalized_conventions}, with the detailed derivation given in Appendix~\ref{app:proberesource}.

For the power-law couplings, the maximum per-site coupling weight satisfies
\begin{equation}
w\lesssim
\begin{cases}
N^{1-\eta/D}, & \eta<D,\\
\log N, & \eta=D,\\
1, & \eta>D.
\end{cases}
\end{equation}
Together with $2W=\sum_i w_i\le Nw$, this determines the coupling dependence of the general bound. For $\alpha>2D$, substitution into the dynamical term of Eq.~\eqref{eq:weighted_probe_bound} gives
\begin{equation}
\mathcal I_Q(t)\lesssim
\begin{cases}
N^{3-2\eta/D}R_L(t)^D, & \eta<D,\\
N(\log N)^2R_L(t)^D, & \eta=D,\\
NR_L(t)^D, & \eta>D.
\end{cases}
\end{equation}

The crossover at $\eta=D$ is set by the coupling weight per site. For $\eta>D$, this weight remains bounded as $N$ increases, and the QFI-growth bound has the same system-size dependence as for local interrogation. For $\eta<D$, the growing coupling weight contributes
an additional factor $N^{2-2\eta/D}$. At $\eta=D$, the correction is logarithmic rather than a new power of $N$. 

Here the fixed-$J$, $\eta<D$ scaling should be viewed as an idealized bare-probe assumption: in physical dimensions ($D\le 3$), direct dipolar ($\eta=3$) and van der Waals ($\eta=6$) tails do not enter $\eta<D$, while bus-mediated couplings generally acquire an $N$-dependent scaling of $J$. Section~\ref{sec:discussion} and Appendix~\ref{app:giant_atoms} give a separate example with superextensive weight and a sinusoidal exchange profile.

\subsection{Truncated probe}\label{sec:truncated}

Next, we turn to the spatially truncated case, in which the interrogation couples only pairs within a cutoff distance $R_0$. Off-resonant Rydberg dressing can generate effective ground-state interactions with a soft-core spatial profile~\cite{honer2010,glaetzle2015,zeiher2016}. The interaction is approximately constant at short distances and decreases beyond a characteristic radius. This spatial structure motivates a simple model in which the couplings are uniform within a prescribed range and vanish outside it. Replacing the smooth crossover and the decaying tail by a sharp cutoff, we consider
\begin{equation}
g_{ij}=
\begin{cases}
J, & 0<d_{ij}\le R_0,\\
0, & d_{ij}>R_0,
\end{cases}
\end{equation}
where $J$ sets the coupling strength and $R_0$ specifies the interrogation range. Following the bare-probe convention, we first keep $J$ fixed and examine how the QFI bound depends on $R_0$.

For a cutoff range $1\le R_0\lesssim L$, the number of coupled neighbors per site is of order $R_0^D$. The corresponding coupling weights therefore satisfy
\begin{equation}
w\lesssim R_0^D,
\qquad
W\lesssim NR_0^D.
\end{equation}
For $\alpha>2D$, substitution into the dynamical term of Eq.~\eqref{eq:weighted_probe_bound} yields
\begin{equation}
\mathcal I_Q(t)\lesssim NR_0^{2D}R_L(t)^D.
\end{equation}

To examine how the interrogation range affects the system-size scaling, we take $R_0\sim N^\beta$, with $\beta\in[0,1/D]$. The bound then becomes
\begin{equation}
\mathcal I_Q(t)\lesssim N^{1+2D\beta}R_L(t)^D.
\end{equation}
For $\beta=0$, the range and coupling weight per site remain finite, giving the same leading scaling as the local-probe bound. For $\beta>0$, the increasing number of coupled neighbors contributes the additional factor $N^{2D\beta}$. Likewise, increasing $R_0\sim N^\beta$ at fixed $J$ is an idealized scaling assumption: in weak off-resonant Rydberg dressing~\cite{honer2010,glaetzle2015,zeiher2016}, $J$ and $R_0$ cannot be tuned independently, and extending $R_0$ at fixed dressing fraction weakens $J$ strongly enough to reduce the per-site weight (for $D<6$).

\section{Bounds on the metrological enhancement exponent}\label{sec:bounds}

We now turn from bounds on the dynamical growth of the QFI in Sec.~\ref{sec:nlinterrodyna} to the resulting preparation-time-limited metrological performance. The relevant quantity is the exponent $\Delta$ introduced in Eq.~\eqref{eq:Delta_definition}, which characterizes the scaling of the time-normalized QFI, $\mathcal I_Q/t_p$, with system size. Our goal in this section is to derive upper bounds on $\Delta$ for the interrogation families introduced above, focusing on the leading large-$N$ scaling for preparation times $t_p=\Omega(1)$.

For $\alpha>2D$, we combine the dynamical and spectral-width bounds as follows. First, the dynamical bound on
$\mathcal I_Q(t)$ constrains how quickly a target QFI can be generated under the preparation dynamics, and therefore yields a lower bound on the preparation time $t_p$ required to reach that target. Second, the spectral-width bound limits the largest QFI achievable for the chosen interrogation operator. Combining these two ingredients yields an upper bound on $\Delta$. For $\alpha\le2D$, the spectral-width bound alone suffices to obtain the
corresponding exponent bounds.

\subsection{Local baseline}\label{sec:localbase}

We begin with the standard local interrogation operator
\begin{equation}
H_S=\sum_i H_i .
\end{equation}
In this case, Ref.~\cite{chu2023} showed that
\begin{equation}
\mathcal{I}_Q(t)\lesssim N\,R_L(t)^D,
\label{eq:qfi_local_bound}
\end{equation}
where $R_L(t)$ is the effective light-cone radius generated by the preparation dynamics. For $\alpha>2D$, combining this with the corresponding spectral-width bound, $\mathcal{I}_Q^{\max}\le \|\sum_i H_i\|_s^2\lesssim N^2$, yields the light-cone-limited branches below. For $\alpha\le 2D$, using the spectral-width bound directly gives
\begin{equation}
\Delta\le 1-\log_N t_p+O(1/\log N),
\label{eq:Delta_spectrum_bound}
\end{equation}
which, together with $t_p=\Omega(1)$, gives the leading cap $\Delta\le 1$ in the large-$N$ limit, up to $O(1/\log N)$ corrections (a convention used throughout this section). Summarizing all regimes, the local-probe strong precision limits read
\begin{equation}
\Delta \le
\begin{cases}
1-\dfrac{1}{D}, & \alpha>2D+1,\\[6pt]
1-\dfrac{\xi}{D}, & 2D<\alpha\le 2D+1,\\[6pt]
1, & \alpha\le 2D,
\end{cases}
\label{eq:Delta_local_bound}
\end{equation}
with $\xi=\alpha-2D-\delta$ as in Eq.~\eqref{eq:lightcone_scaling}.

\subsection{Power-law probe}\label{sec:powerlawbounds}

We next consider the power-law two-body interrogation operator
\begin{equation}
H_\eta=\sum_{i<j}\frac{J}{d_{ij}^{\eta}}\,H_iH_j .
\label{eq:powerlaw_probe_sec4}
\end{equation}
As shown in Sec.~\ref{sec:nlinterrodyna} and derived in Appendix~\ref{app:DerivDetails}, for $\alpha>2D$, the QFI-growth bound is
\begin{equation}
\mathcal{I}_Q(t)\lesssim
\begin{cases}
N^{3-2\eta/D}R_L(t)^D, & \eta<D,\\[4pt]
N\,R_L(t)^D, & \eta>D.
\end{cases}
\label{eq:qfi_powerlaw_bound_sec4}
\end{equation}
The spectral-width bound gives
\begin{equation}
\mathcal{I}_Q^{\max}\lesssim
\begin{cases}
N^{4-2\eta/D}, & \eta<D,\\[4pt]
N^2, & \eta>D.
\end{cases}
\label{eq:qfi_powerlaw_spectral}
\end{equation}

Thus, for $\eta>D$, the power-law family reduces to the same local-like scaling sector as the strictly local probe. The case $\eta=D$ is marginal: the algebraic enhancement is replaced by logarithmic corrections,
\begin{equation}
\mathcal{I}_Q(t)\lesssim N(\log N)^2 R_L(t)^D,
\qquad
\mathcal{I}_Q^{\max}\lesssim N^2(\log N)^2.
\label{eq:qfi_powerlaw_marginal}
\end{equation}
Accordingly, $\eta = D$ does not define a distinct exponent-level sector; it differs from the local-like result only by an additional logarithmic term $2\log_N(\log N)$, which vanishes in the thermodynamic limit.

For $\eta<D$ and $\alpha>2D$, Eqs.~\eqref{eq:qfi_powerlaw_bound_sec4} and \eqref{eq:qfi_powerlaw_spectral} determine the light-cone-limited exponent bounds, while for $\alpha\le 2D$ the spectral-width bound~\eqref{eq:qfi_powerlaw_spectral} together with $t_p=\Omega(1)$ directly gives the leading cap $\Delta\le 3-2\eta/D$ (see Appendix~\ref{app:DerivDetails}). Summarizing all regimes, we obtain
\begin{equation}
\Delta \le
\begin{cases}
3-\dfrac{2\eta+1}{D}, & \alpha>2D+1,\\[6pt]
3-\dfrac{2\eta}{D}-\dfrac{\xi}{D}, & 2D<\alpha\le 2D+1,\\[6pt]
3-\dfrac{2\eta}{D}, & \alpha\le 2D.
\end{cases}
\label{eq:Delta_powerlaw_bound}
\end{equation}

Equation~\eqref{eq:Delta_powerlaw_bound} shows that, in the bare-probe convention, the upper bound on $\Delta$ is lifted relative to the local baseline whenever $\eta<D$, with an excess $2(1-\eta/D)$ that grows monotonically as $\eta$ decreases.

\subsection{Truncated probe}\label{sec:truncatedbounds}

We next consider the truncated two-body interrogation operator
\begin{equation}
H_{R_0}=\sum_{i<j,\,d_{ij}\le R_0} J\,H_iH_j .
\label{eq:truncated_probe_sec4}
\end{equation}

As shown in Sec.~\ref{sec:nlinterrodyna} and derived in Appendix~\ref{app:DerivDetails}, the QFI-growth bound is
\begin{equation}
\mathcal{I}_Q(t)\lesssim N^{1+2D\beta}R_L(t)^D,\qquad \alpha > 2D,
\label{eq:qfi_truncated_bound_sec4}
\end{equation}
while the spectral-width bound gives
\begin{equation}
\mathcal{I}_Q^{\max}\lesssim N^{2+2D\beta}.
\label{eq:qfi_truncated_spectral}
\end{equation}
For $R_0\sim N^\beta$ with $\beta\in[0,1/D]$, combining Eqs.~\eqref{eq:qfi_truncated_bound_sec4} and~\eqref{eq:qfi_truncated_spectral} for $\alpha>2D$, while applying the spectral-width bound~\eqref{eq:qfi_truncated_spectral} together with $t_p=\Omega(1)$ for $\alpha\le 2D$ (see Appendix~\ref{app:DerivDetails}), yields
\begin{equation}
\Delta \le
\begin{cases}
1+2D\beta-\dfrac{1}{D}, & \alpha>2D+1,\\[6pt]
1+2D\beta-\dfrac{\xi}{D}, & 2D<\alpha\le 2D+1,\\[6pt]
1+2D\beta, & \alpha\le 2D.
\end{cases}
\label{eq:Delta_truncated_bound}
\end{equation}

This family interpolates between the local-like and global-range limits. For $\beta=0$, the cutoff remains finite and Eq.~\eqref{eq:Delta_truncated_bound} reduces to the local-probe result. At the opposite extreme, $\beta=1/D$ implies $R_0\sim N^{1/D}$, so the cutoff spans the system and the truncated probe effectively includes all two-body pairs. At the exponent-counting level, this coincides with the power-law family at $\eta=0$, and the two bound formulas agree accordingly.

\subsection{Summary under normalized-probe conventions}\label{sec:normalized_conventions}

The bounds above are derived under the bare-probe convention, in which the coupling strength is kept fixed as the system size grows. One may also impose a normalized probe-resource convention by rescaling the interrogation Hamiltonian as
\begin{equation}
  H_S \rightarrow H_S^{(\chi)}
  =
  \frac{1}{\mathcal N_N} H_S,
  \qquad
  \mathcal N_N \sim N^\chi .
\end{equation}
Because the QFI is quadratic in the generator, this normalization suppresses the QFI-growth bounds and the spectral-width bounds by a factor $N^{-2\chi}$. The derivation is given in Appendix~\ref{app:proberesource}; here we summarize the resulting exponent-level changes.

For the power-law probe with $\eta<D$, the bare QFI-growth bound
\begin{equation}
  \mathcal{I}_Q(t) \lesssim N^{3-2\eta/D} R_L(t)^D
\end{equation}
becomes
\begin{equation}
  \mathcal{I}_Q^{(\chi)}(t) \lesssim N^{3-2\eta/D-2\chi} R_L(t)^D .
\end{equation}
Accordingly, the corresponding bound on $\Delta$ is shifted by
\begin{equation}
  \Delta_{\eta,\chi}
  =
  \Delta_{\eta,0}-2\chi ,
\end{equation}
where $\Delta_{\eta,0}$ denotes the bare-probe upper bound in Eq.~\eqref{eq:Delta_powerlaw_bound}. The weakest normalization that saturates a fixed per-site coupling budget, or an extensive total interrogation weight for $\eta<D$, has
\begin{equation}
  \chi = 1-\eta/D .
\end{equation}
Under this normalization, the geometric lifting factor $N^{2-2\eta/D}$ is removed at the exponent-counting level, and the bound returns to the local-like scaling sector.

For the truncated probe with $R_0\sim N^\beta$, the same normalization gives
\begin{equation}
  \mathcal{I}_Q^{(\chi)}(t) \lesssim N^{1+2D\beta-2\chi} R_L(t)^D ,
\end{equation}
and hence
\begin{equation}
  \Delta_{\beta,\chi}
  =
  \Delta_{\beta,0}-2\chi ,
\end{equation}
where $\Delta_{\beta,0}$ denotes the bare-probe bound in
Eq.~\eqref{eq:Delta_truncated_bound}. The weakest normalization that saturates the per-site or extensive total-weight budget has
\begin{equation}
  \chi = D\beta .
\end{equation}
This removes the bare geometric factor $N^{2D\beta}$ from the exponent-level bound as well. Equivalently, these normalized conventions place the nonlocal interrogation generator in the same spectral-width scaling sector as a standard local probe, $\|H_S^{(\chi)}\|_s=O(N)$, rather than allowing the spectral width to grow superextensively as in the bare fixed-$J$ convention.

\section{Interpretation of the strong precision limits}\label{sec:interpretation}

\begin{figure}[t]
\centering
\includegraphics[width=0.9\linewidth]{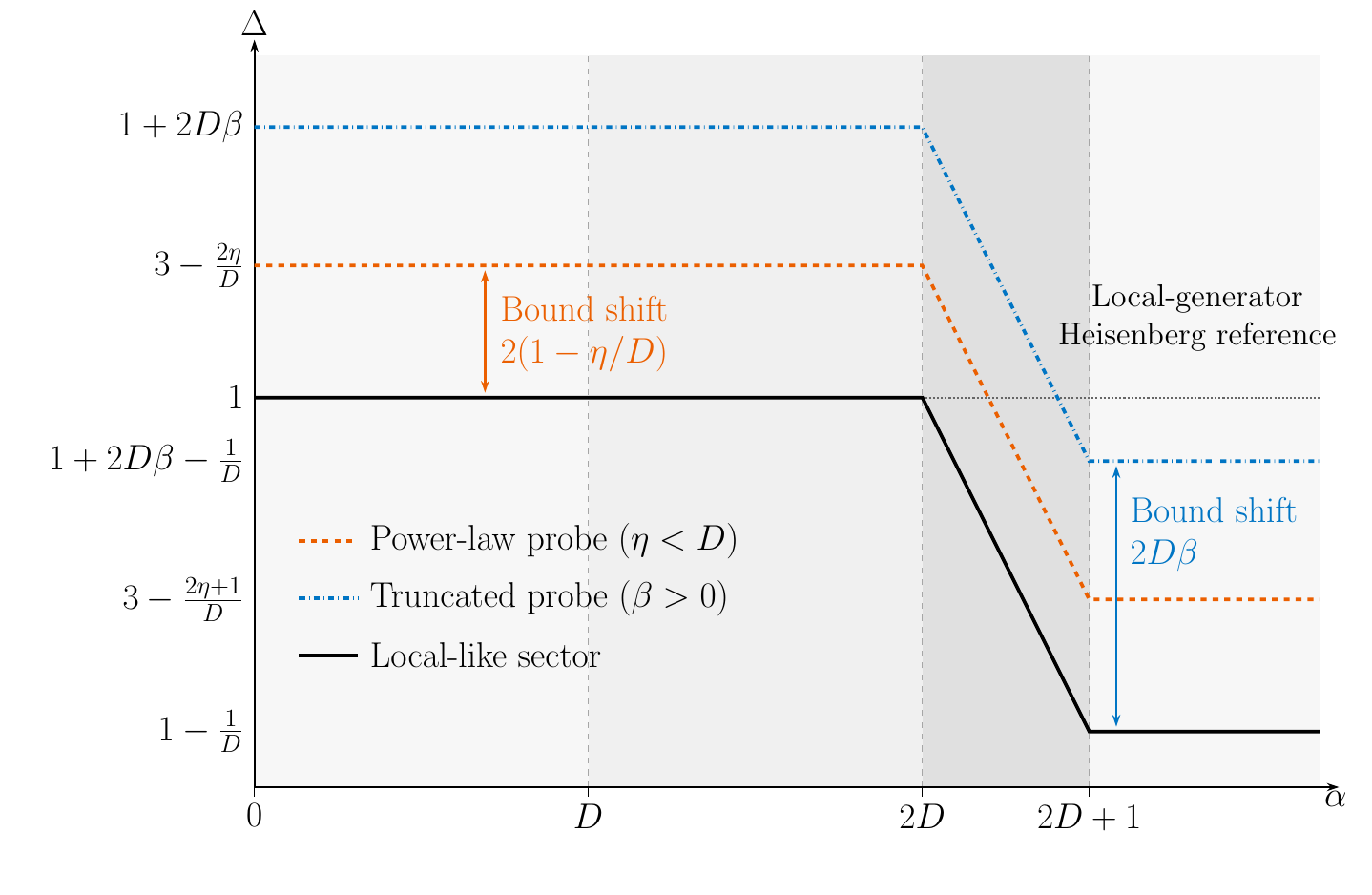}
\caption{Schematic plot of the leading large-$N$ upper bounds on the metrological enhancement exponent $\Delta$ as a function of the decay exponent $\alpha$ of the preparation Hamiltonian in $D$ dimensions under the bare-probe convention. The solid curve gives the common bound for local probes, power-law probes with $\eta\ge D$, and truncated probes with $\beta=0$. The colored dotted curves give the bounds for power-law probes with $\eta<D$ and truncated probes with $\beta>0$. These bounds exceed the local-probe bound by $2(1-\eta/D)$ and $2D\beta$, respectively. The horizontal line marks the local-generator Heisenberg benchmark $\Delta=1$, and the vertical dashed line at $\alpha=D$ separates the quasi-locality-breakdown ($\alpha\le D$) and exponential-light-cone ($D<\alpha\le 2D$) regimes, both of which share the same spectral-width plateau (shown schematically for $D>1$ and illustrative probe parameters).}
\label{fig:schematic}
\end{figure}

Figure~\ref{fig:schematic} summarizes the leading large-$N$ upper bounds on $\Delta$ under the bare-probe convention and highlights how two distinct mechanisms govern the scaling. Horizontally, the piecewise dependence on $\alpha$ is fixed by the preparation dynamics: for $\alpha>2D$, operator spreading restricts correlations to an effective causal volume $R_L(t)^D$, whereas for $\alpha\le 2D$, the plateaus represent spectral-width caps. Vertically, the displacement of the nonlocal curves relative to the local baseline is determined solely by the interrogation geometry through the per-site coupling weight $w$. For the spatially regular profiles considered here, $Ww=\Theta(Nw^2)$, so the dynamical term in Eq.~\eqref{eq:weighted_probe_bound} scales as $Nw^2R_L(t)^D$, while the spectral-width cap scales as $N^2w^2$ whenever $\|H_S\|_s=\Theta(W)$. The same geometric factor $w^2$ thus dresses both bounds: once preparation spreads local operators over a radius $R_L(t)$, a sufficiently extended two-body probe couples that causal region to many more pairwise channels than a local generator. In the power-law family, $w^2\sim N^{2-2\eta/D}$ produces an exponent-level lift only for $\eta<D$, whereas for $\eta\ge D$ the per-site weight remains bounded (up to logarithms at $\eta=D$) and the bound collapses onto the local-like curve. In the truncated family, $w^2\sim R_0^{2D}\sim N^{2D\beta}$ interpolates continuously between the local-like ($\beta=0$) and global-range ($\beta=1/D$) limits.

A one-dimensional chain with $\alpha>3$ illustrates both the appeal and the subtlety of this lifting. Under bare couplings, the local-probe bound $\Delta\le 0$ precludes preparation-time-limited scaling beyond the SQL, whereas the nonlocal upper bounds relax to $\Delta\le 2(1-\eta)$ for $0\le\eta<1$ and $\Delta\le 2\beta$ for $0<\beta\le 1$, exceeding the local-generator Heisenberg benchmark $\Delta=1$ whenever $\eta<1/2$ or $\beta>1/2$. As established in Sec.~\ref{sec:normalized_conventions}, however, this vertical shift is not a convention-independent violation of the Heisenberg limit. Consistent with resource-accounting analyses of nonlinear and criticality-based metrology~\cite{boixo2007,zwierz2010,zwierz2012,rams2018}, the excess above $\Delta=1$ reflects the superextensive growth of the bare generator's spectral width $\|H_S\|_s=\Theta(Nw)$. Rescaling $H_S\to H_S/\mathcal{N}_N$ with $\mathcal{N}_N\sim N^\chi$ lowers the exponent bounds uniformly by $2\chi$; in particular, fixing the maximum per-site coupling weight restores $\|H_S/\mathcal{N}_N\|_s=O(N)$ and collapses both nonlocal families back onto the local baseline. The bare curves in Fig.~\ref{fig:schematic} therefore isolate the geometric contribution of a fixed-$J$ two-body generator under a specified resource convention.

A natural question is how much of this bare geometric factor already arises without entangling state preparation, as in the $N^{2k-1}$ product-state scaling of collective nonlinear generators~\cite{boixo2007,napolitano2011}. For spin-$1/2$ probes with $g_{ij}\ge 0$ and $H_i=\mathbf{n}_i\cdot\mathbf{S}_i$ ($|\mathbf{n}_i|=1$), a pure product input with the same $N$-independent tilt $\braket{ H_i}=\mu$ at every site, $0<|\mu|<1/2$, already yields
\begin{equation}
\mathcal{I}_Q^{\mathrm{prod}}
\sim \sum_i w_i^2 + \sum_{i<j} g_{ij}^2
\sim \frac{W^2}{N}
\label{eq:short_product_reference}
\end{equation}
for the spatially regular coupling profiles studied here (see Appendix~\ref{app:DerivDetails}). Comparing Eq.~\eqref{eq:short_product_reference} with Eq.~\eqref{eq:weighted_spectral_interpretation} clarifies the division of labor between state preparation and interrogation: the bare geometric factor $W^2/N=\Theta(Nw^2)$ does not originate from entanglement generated during preparation, as it already sets the $t=0$ scale where $R_L(0)^D/N\sim 1/N$. Entangling preparation instead governs the causal filling factor $\min\{1,R_L(t)^D/N\}$, which can lift the QFI from the product-input scale $\Theta(W^2/N)$ toward the spectral-width ceiling $\Theta(W^2)$. In particular, for one-dimensional short-range preparation ($D=1$, $\alpha>3$), this $t=0$ tilted-product scale already matches the preparation-time-limited bare upper bounds $\Delta\le 2(1-\eta)$ and $\Delta\le 2\beta$ at $t_p=O(1)$, just as product states saturate $\Delta\le 0$ for local interrogation; entangling preparation can add an extra exponent gain only when $D>1$ or $\alpha\le 2D+1$. Note that Eq.~\eqref{eq:short_product_reference} characterizes the input state prior to encoding; the two-body unitary $e^{-i\theta H_S}$ can itself generate entanglement during interrogation.

Finally, these scaling relations are upper bounds rather than achievability statements. A larger bare upper bound does not guarantee higher attainable QFI for a given prepared state and measurement, and conversely, the coincidence of normalized upper bounds does not establish a general absence of nonlocal advantage. Separating the generator scale from correlation spreading thus motivates a direct dynamical comparison in a concrete model: we next examine how local and nonlocal probes perform at finite size and finite preparation time in a one-dimensional Ising chain under both bare and normalized conventions.

\section{Numerics}\label{sec:numerics}

To complement the analytical bounds above, we simulate the two-stage protocol on a one-dimensional open spin-$1/2$ chain. Starting from a product input, the resource state is evolved under a long-range Ising preparation Hamiltonian and then interrogated by either a local generator or one of the two programmable two-body probe families from Sec.~\ref{sec:nlinterrodyna}. Because the analytical results are general upper bounds, they are not expected to be saturated by this specific initial state and restricted probe class. Rather, our aim is to examine how the interrogation geometry modifies both the finite-time QFI and the time-normalized QFI under identical preparation dynamics, and how this comparison depends on the probe-resource convention.

We consider a chain of $N$ spins ($i=1,\dots,N$) initialized in the $x$-polarized product state
\begin{equation}
\ket{\psi_0}=\bigotimes_{i=1}^{N}\ket{+_x}_i ,
\end{equation}
and evolved under the Kac-normalized long-range Ising Hamiltonian
\begin{equation}
H_e=\sum_{i<j}J^{(e)}_{ij}S_i^zS_j^z,
\qquad
J^{(e)}_{ij}=\frac{4}{\mathcal{N}_{\alpha,N}d_{ij}^{\alpha}},
\label{eq:numerical_preparation}
\end{equation}
where $S_i^{x,y,z}=\sigma_i^{x,y,z}/2$, $d_{ij}=|i-j|$, and $\hbar=1$. The factor of $4$ converts between spin-$1/2$ and Pauli operators ($4S_i^zS_j^z=\sigma_i^z\sigma_j^z$), matching the time convention of Ref.~\cite{chu2023}. In the simulations, we adopt the standard one-dimensional asymptotic Kac factor of Ref.~\cite{chu2023},
\begin{equation}
\mathcal{N}_{\alpha,N}=
\begin{cases}
N^{1-\alpha}, & \alpha<1,\\
\log N, & \alpha=1,\\
1, & \alpha>1,
\end{cases}
\label{eq:numerical_kac}
\end{equation}
which shares the asymptotic scaling of Eq.~\eqref{eq:kac_norm} while differing by an $O(1)$ finite-$N$ factor. Equation~\eqref{eq:numerical_kac} fixes a common clock for all probes: both local and two-body generators are evaluated on the same state $e^{-itH_e}\ket{\psi_0}$ at the same preparation time $t$. We study four representative preparation exponents, $\alpha=0.5, 1.5, 2.5, 3.5$, spanning the locality regimes of Sec.~\ref{sec:theoreticalframework}. In one dimension, $\alpha=0.5$ lies in the $\alpha\le D$ sector governed analytically by the spectral-width cap, so the finite-size scaling analysis performed below at this value of $\alpha$ does not test saturation of a light-cone bound.

For the interrogation stage, we evaluate the local probe $\sum_i H_i(\phi)$ alongside the two nonlocal families of Sec.~\ref{sec:nlinterrodyna}. Following Ref.~\cite{chu2023}, and because $\ket{\psi_0}$ is polarized along $x$, we restrict the single-site generator to the transverse $yz$ plane,
\begin{equation}
H_i(\phi)=\sin\phi\,S_i^y+\cos\phi\,S_i^z,
\end{equation}
and optimize the QFI over a common angle $\phi\in[0,\pi)$ at each time $t$. Setting the microscopic coupling strength $J=1$ for the bare-probe calculations, the power-law and truncated two-body generators are
\begin{align}
H_\eta(\phi)&=\sum_{i<j}\frac{1}{d_{ij}^{\eta}}\,H_i(\phi)H_j(\phi),\\
H_{R_0}(\phi)&=\sum_{i<j,\, d_{ij}\le R_0(N)} H_i(\phi)H_j(\phi),
\end{align}
with integer cutoff $R_0(N)=\min\{N-1,\lfloor N^\beta\rfloor\}$ and $\beta\in[0,1]$ in one dimension. The local probe $\sum_i H_i(\phi)$ is evaluated on the same prepared states and provides a common baseline for both two-body families. Throughout this section, the numerical comparison is restricted to these common-direction generators rather than an exhaustive optimization over all two-body probes.

For each probe family, we define the angle-optimized QFI at time $t$ by
\begin{equation}
\mathcal{I}_Q(t)
\equiv\max_{\phi}\,\mathcal{I}_Q[\rho(t),H_S(\phi)].
\end{equation}
Because the prepared state $\ket{\psi(t)}$ is pure, $\mathcal{I}_Q[\rho(t),H_S(\phi)]=4\operatorname{Var}_{\psi(t)}H_S(\phi)$. Since $H_e$ is a pairwise Ising Hamiltonian diagonal in the $S^z$ basis and $\ket{\psi_0}$ is a product state, both the local and two-body QFI can be evaluated exactly using the analytical correlation-function formalism of Ref.~\cite{fossfeig2013}. Specifically, the variance of a two-body generator requires correlations on at most four sites; tracing analytically over the remaining spins, reducing repeated-site operators with the spin-$1/2$ algebra, and contracting with the probe couplings yields the exact variance. The resulting angular dependence contains only the harmonics $0$, $2\phi$, and $4\phi$, so the global optimum over $\phi\in[0,\pi)$ follows directly from its stationary points without semiclassical approximations or statistical sampling. Appendix~\ref{app:exact_numerics} gives the moment formula and the numerical checks; comparisons with direct Hilbert-space evolution for small systems agree to numerical precision.

In the preparation-time-limited setting, the relevant figure of merit is not $\mathcal{I}_Q(t)$ alone, but the time-normalized QFI  $\mathcal{I}_Q(t)/t$. Because $\ket{\psi_0}$ is orthogonal to the $yz$ interrogation plane, $\braket{ H_i(\phi)}=0$ at $t=0$, yet the initial QFI is already nonzero: it equals $N$ for the local probe and $\frac{1}{4}\sum_{i<j}g_{ij}^2$ for either two-body probe. In particular, restricting $H_i(\phi)$ to the $yz$ plane orthogonal to $\ket{\psi_0}$ suppresses the $\sum_i w_i^2$ tilted-product term in Eq.~\eqref{eq:short_product_reference} at $t=0$, so the finite-time growth below reflects correlations generated dynamically by $H_e$. Consequently, $\mathcal{I}_Q(t)/t$ diverges as $t\to 0^+$ when $O(1)$ encoding and measurement overheads are omitted. This short-time behavior is dominated by the small denominator $t$ rather than by correlation buildup during state preparation, and lies outside the $t_p=\Omega(1)$ regime captured by $\Delta$ in Sec.~\ref{sec:metroenhanex}. We therefore evaluate the preparation-time-aware optimum after the rate enters its regular finite-time regime, defining
\begin{equation}
t^\ast=\operatorname*{arg\,max}_{t\in\mathcal{W}_{\mathrm{reg}}}
\frac{\mathcal{I}_Q(t)}{t}.
\label{eq:numerical_conditional_peak}
\end{equation}
On the unsmoothed time grid, $\mathcal{W}_{\mathrm{reg}}$ begins at the first sustained rise of three consecutive time steps after the initial decline, and a peak is accepted only if it lies inside $\mathcal{W}_{\mathrm{reg}}$ and exceeds its starting value by at least $10\%$. The discrete acceptance rule is stated explicitly in Appendix~\ref{app:exact_numerics}.

\begin{figure*}[t]
  \centering
  \includegraphics[width=0.98\linewidth]{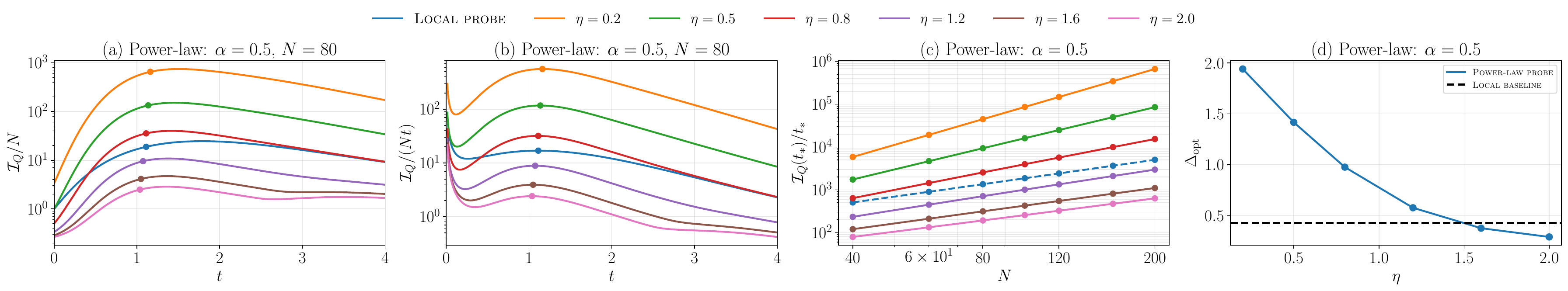}
\caption{
Power-law probe for $\alpha=0.5$, evaluated with exact Ising correlations.
(a) Time evolution of $\mathcal{I}_Q/N$ at $N=80$ for the local baseline and for power-law probes with different decay exponents $\eta$. The markers give the values at the times $t^\ast$ selected in panel (b).
(b) Time evolution of $\mathcal{I}_Q/(Nt)$ for the same probes. Markers denote the accepted interior peaks in the regular time window of Eq.~\eqref{eq:numerical_conditional_peak}.
(c) Log-log fits of $\mathcal{I}_Q(t^\ast)/t^\ast$ over $N=40,60,80,100,120,160,200$.
(d) Extracted effective exponent $\Delta_{\mathrm{opt}}$ as a function of $\eta$. The dashed line denotes the local baseline. These finite-size exponents refer to the bare-probe convention.}
  \label{fig:case1_combined}
\end{figure*}

\begin{figure*}[t]
  \centering
  \includegraphics[width=0.98\linewidth]{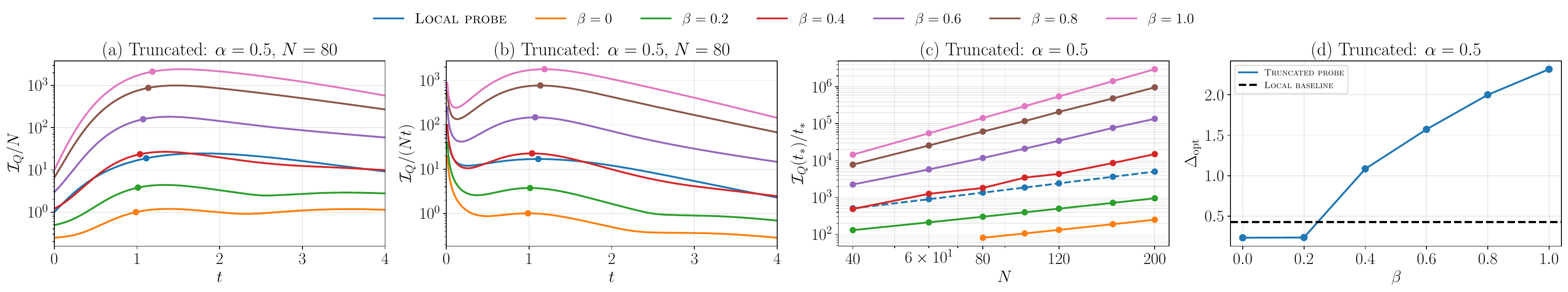}
\caption{
Truncated probe for $\alpha=0.5$, evaluated with exact Ising correlations.
(a) Time evolution of $\mathcal{I}_Q/N$ at $N=80$ for the local baseline and for truncated probes with different $\beta$. Markers give the values at the times selected in panel (b).
(b) Time evolution of $\mathcal{I}_Q/(Nt)$ and the accepted interior peaks.
(c) Log-log fits of the selected rates. The $\beta=0$ fit uses $N=80,100,120,160,200$; the other profiles use all seven sizes from $N=40$ to $200$.
(d) Extracted effective exponent $\Delta_{\mathrm{opt}}$ as a function of $\beta$, with the local baseline shown by the dashed line. The integer cutoff is $R_0=\min\{N-1,\lfloor N^\beta\rfloor\}$; all results use bare couplings.}
  \label{fig:case2_combined}
\end{figure*}

To quantify the finite-size scaling of the optimal time-normalized QFI, we define the effective exponent $\Delta_{\mathrm{opt}}$ through
\begin{equation}
\frac{\mathcal{I}_Q(t^\ast)}{t^\ast}\sim N^{1+\Delta_{\mathrm{opt}}},
\end{equation}
extracted in practice from an unweighted log-log linear fit of $\mathcal{I}_Q(t^\ast)/t^\ast$ versus $N$. For $\alpha=0.5$, we evaluate the dynamics over $0\le t\le 4$ with grid spacing $0.0125$ across seven system sizes, $N=40, 60, 80, 100, 120, 160$, and $200$. All seven sizes enter the power-law fits. In the truncated family, $\beta=0$ meets the peak criterion only for $N\ge80$, while the other five profiles use all seven sizes. The resulting $\Delta_{\mathrm{opt}}$ characterizes the finite-size scaling of the peaks selected in Figs.~\ref{fig:case1_combined} and~\ref{fig:case2_combined}.

We first examine $\alpha=0.5$, where a clear interior peak of the QFI rate is resolved within the sampled time window. Figure~\ref{fig:case1_combined} summarizes the bare-coupling results for the power-law probe across $\eta=0.2, 0.5, 0.8, 1.2, 1.6$, and $2.0$. At $N=80$, Fig.~\ref{fig:case1_combined}(a) shows that smaller values of $\eta$ yield a substantially larger $\mathcal{I}_Q/N$ over broad intermediate-time intervals. Because the microscopic coupling is held fixed, decreasing $\eta$ increases both the interaction range and the total coupling weight of the generator, so this enhancement incorporates the growth in encoding resource. The corresponding QFI rates $\mathcal{I}_Q/(Nt)$ are shown in Fig.~\ref{fig:case1_combined}(b). Because the optimal preparation times $t^\ast$ remain comparable across probes (e.g., $t^\ast\simeq 1.16$ for $\eta=0.2$ versus $1.11$ for the local baseline at $N=80$), the enhanced peak rate directly reflects the larger QFI generated by the extended probe on the same prepared state.

Figure~\ref{fig:case1_combined}(c) shows the system-size scaling of the accepted peak rates $\mathcal{I}_Q(t^\ast)/t^\ast$, which follow an approximately linear trend on logarithmic scales over $N=40$ to $200$. The fitted exponents $\Delta_{\mathrm{opt}}$, summarized in Fig.~\ref{fig:case1_combined}(d), decrease monotonically with $\eta$, from $1.941$ at $\eta=0.2$ to $0.290$ at $\eta=2.0$, compared with $0.426$ for the local baseline. Among the sampled values, the bare power-law exponent exceeds the local baseline for $\eta\le 1.2$---reflecting residual finite-size growth of the coupling weight just above the asymptotic $\eta=D=1$ threshold---and falls below it for $\eta=1.6$ and $2.0$. Thus, a spatially extended bare two-body generator does not automatically outperform the local probe even in this finite-size comparison.

Figure~\ref{fig:case2_combined} presents the corresponding bare-coupling results for the truncated probe at $\alpha=0.5$ across $\beta=0, 0.2, 0.4, 0.6, 0.8$, and $1.0$, where nonlocality is controlled by the cutoff range $R_0(N)$ rather than an algebraic tail. As shown in Figs.~\ref{fig:case2_combined}(a) and~\ref{fig:case2_combined}(b), increasing $\beta$ substantially enhances both $\mathcal{I}_Q/N$ and the interior peaks of $\mathcal{I}_Q/(Nt)$, since a larger cutoff couples each spin to more two-body terms and increases the total probe weight. From the log-log fits in Fig.~\ref{fig:case2_combined}(c), the extracted exponent $\Delta_{\mathrm{opt}}$ in Fig.~\ref{fig:case2_combined}(d) grows from $0.233$ at $\beta=0$ to $2.317$ at $\beta=1.0$, sitting below the local baseline ($0.426$) for $\beta=0$ and $0.2$ and above it for $\beta\ge 0.4$. Restricting the local fit to the five sizes ($N\ge 80$) used at $\beta=0$ gives $0.433$, leaving this comparison unchanged. At these system sizes, integer truncation also plays a visible role: for $\beta=0.2$, the cutoff remains fixed at $R_0=2$ across $N\in[40,200]$, so the fitted slope still reflects a fixed-range probe rather than a growing interaction range.

To isolate the role of the growing coupling weight on the same prepared states, we rescale each two-body generator to $H_S/w_N$, where $w_N=\max_i\sum_{j\neq i}|g_{ij}|$ is evaluated on the actual finite chain. Because $w_N$ is independent of $t$ and $\phi$, this normalization divides both $\mathcal{I}_Q(t)$ and $\mathcal{I}_Q(t)/t$ by $w_N^2$ without shifting the optimal times $t^\ast$. As detailed in Table~\ref{tab:normalized_numerics} of Appendix~\ref{app:proberesource}, the resulting normalized exponents lie in the range $0.233$--$0.398$ across all twelve sampled two-body probes, placing every case below the local baseline ($0.426$, or $0.433$ on the five-size set for $\beta=0$). Holding the maximum per-site coupling weight fixed therefore removes the bare-probe exponent gain across both nonlocal families.

\begin{figure}[t]
  \centering
  \includegraphics[width=0.98\linewidth]{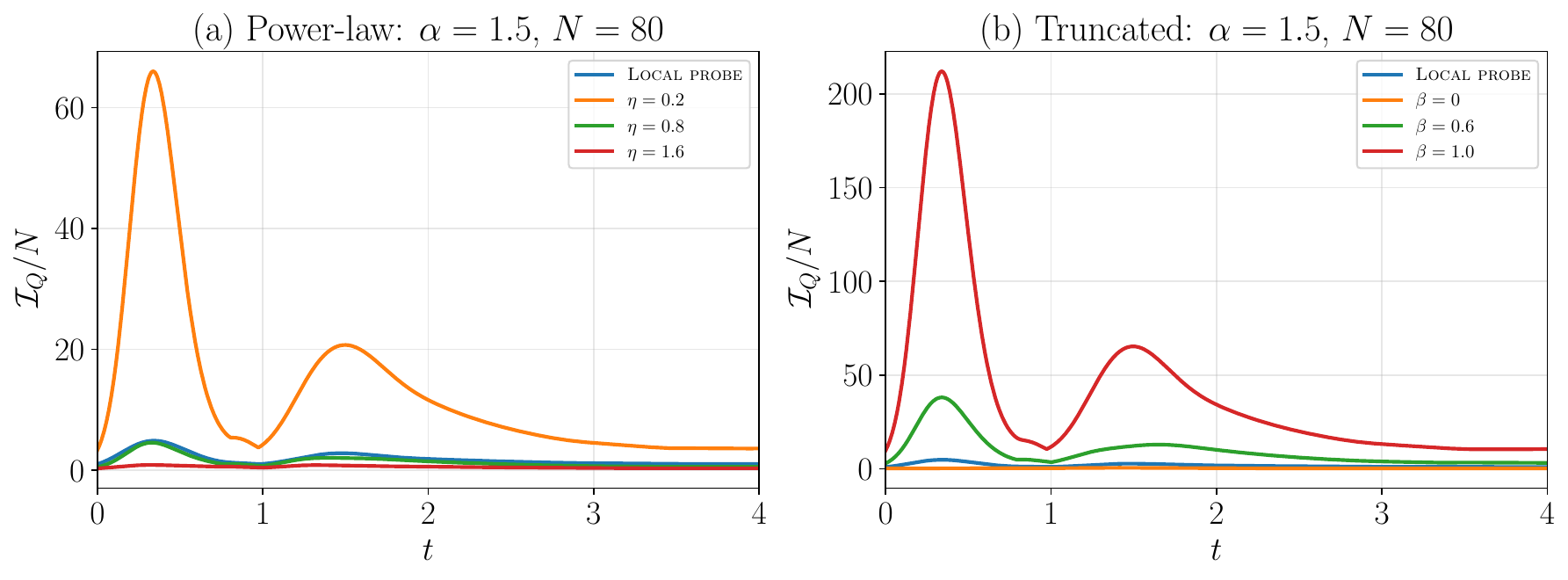}
\caption{
Representative comparison for $\alpha=1.5$ and $N=80$ using exact Ising correlations.
(a) Power-law probe: time evolution of $\mathcal{I}_Q/N$ for the local baseline and for several values of $\eta$.
(b) Truncated probe: the corresponding results for several values of $\beta$. Sufficiently extended bare probes give a larger QFI over broad finite-time intervals. These single-size curves are not used to extract $\Delta_{\mathrm{opt}}$.}
  \label{fig:alpha_gt_1_advantage}
\end{figure}

The numerical behavior changes once $\alpha>1$. Even at $\alpha=0.5$, Figs.~\ref{fig:case1_combined}(b) and~\ref{fig:case2_combined}(b) already show that making the probe more local (larger $\eta$ or smaller $\beta$) flattens the interior peak of $\mathcal{I}_Q/(Nt)$, with $\beta=0$ falling below the $10\%$ rebound threshold at $N=40$ and $60$ (Appendix~\ref{app:exact_numerics}). For $\alpha>1$, the dynamics develop stronger multi-branch oscillations and weaker early rebounds: some probes fail the $10\%$ threshold on an early rebound while others jump between early and late oscillation branches as parameters vary, so extracting a uniform peak-based exponent $\Delta_{\mathrm{opt}}$ across probes is no longer well controlled. We therefore compare the finite-time $\mathcal{I}_Q/N$ dynamics directly at fixed system size $N=80$. As shown in Fig.~\ref{fig:alpha_gt_1_advantage} for $\alpha=1.5$, sufficiently extended bare probes (such as $\eta=0.2$ or $\beta=0.6, 1$) still produce a substantially larger $\mathcal{I}_Q/N$ than the local baseline over broad finite-time intervals.

\begin{figure}[tbp]
  \centering
  \includegraphics[width=0.98\linewidth]{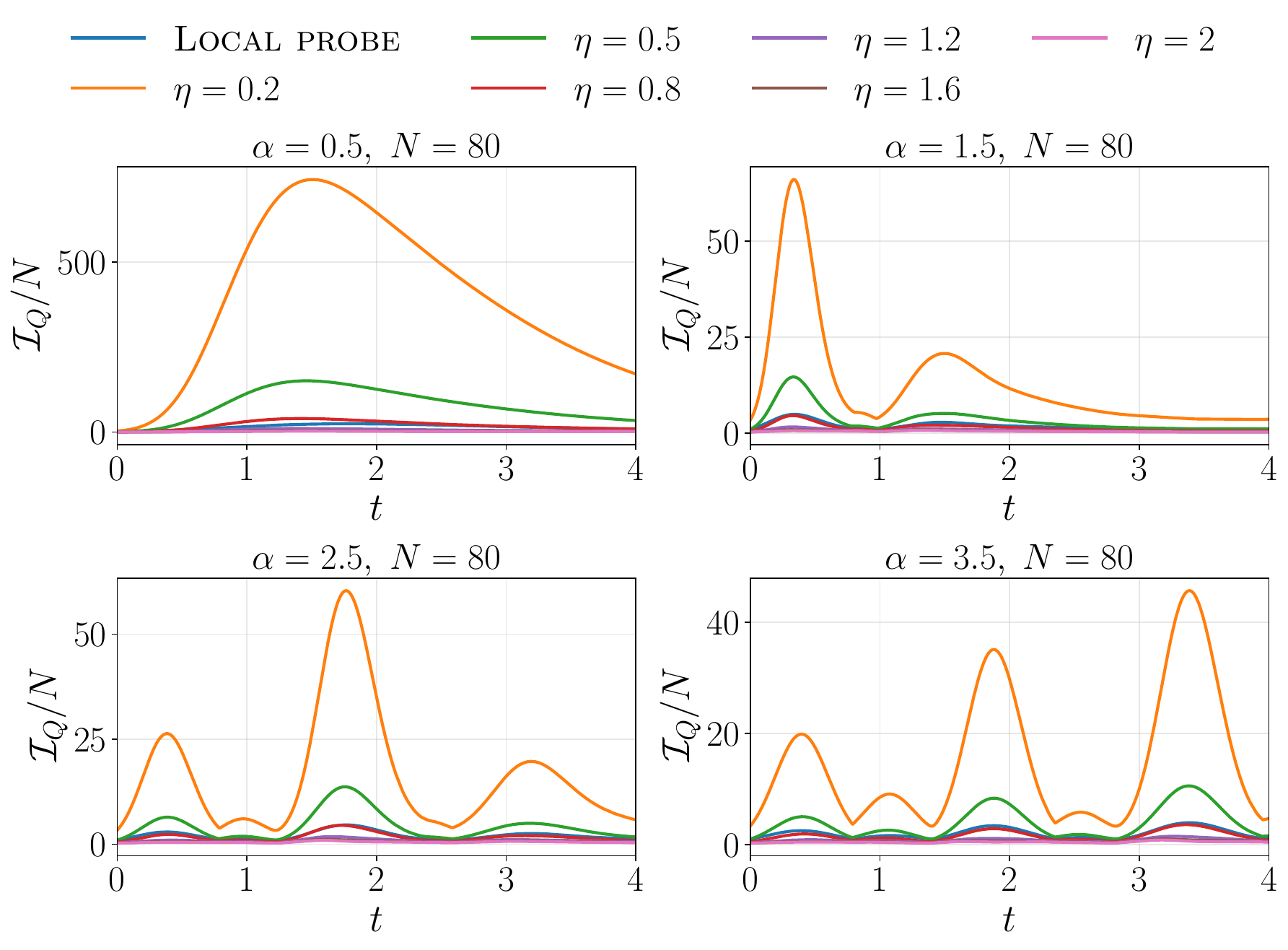}
\caption{
Time evolution of $\mathcal{I}_Q/N$ for the power-law probe at $N=80$. From top left to bottom right, the preparation exponents are $\alpha=0.5,1.5,2.5,3.5$. All curves are evaluated exactly, with a common preparation-time convention for the local and two-body probes. Smaller $\eta$  produces a larger response over broad intermediate-time windows, while larger $\alpha$ introduces stronger finite-time oscillations.}
  \label{fig:larger_alpha_extra}
\end{figure}

The broader power-law scan in Fig.~\ref{fig:larger_alpha_extra} shows how the response changes across the four preparation exponents. As $\alpha$ increases, the curves develop stronger oscillations and a more complicated finite-time structure. Consequently, even when an extended bare probe such as $\eta=0.2$ still passes the $10\%$ rebound criterion (evaluated on the nonuniform $N=80$ grids of Appendix~\ref{app:exact_numerics}), the accepted peak of $\mathcal{I}_Q(t)/t$ can shift between different oscillation branches---occurring near $t^\ast\simeq 0.259$ at $\alpha=1.5$ and near $t^\ast\simeq 1.855$ at $\alpha=3.5$, whereas the early candidate at $\alpha=2.5$ falls below the $10\%$ threshold.

\section{Discussion and outlook}\label{sec:discussion}

We have extended the preparation-time-limited strong precision limit from local interrogation~\cite{chu2023} to programmable nonlocal two-body probes. For resource states prepared from product inputs under long-range interactions, the common weighted bound in Eq.~\eqref{eq:weighted_probe_bound} separates the causal bottleneck set by correlation spreading during preparation from the interrogation geometry encoded in the coupling weights. Under the bare-probe convention of fixed microscopic coupling strength, sufficiently extended power-law ($\eta<D$) and truncated ($\beta>0$) probes lift both the QFI-growth bound and the leading bound on $\Delta$ relative to the local baseline, reflecting the superextensive growth of the generator's spectral width. Rescaling the generator shifts these exponent bounds accordingly, and holding the maximum per-site coupling weight fixed restores the local-probe scaling sector. Because these relations are upper bounds under specified resource conventions, they establish scaling ceilings rather than guaranteeing attainability or ruling out finite-size nonlocal gains in concrete protocols.

Our exact numerical simulations of a one-dimensional long-range Ising chain complement these analytical results. At $\alpha=0.5$, extending the bare two-body generator (smaller $\eta$ or larger $\beta$) increases both the finite-time QFI and the fitted exponent $\Delta_{\mathrm{opt}}$ of the time-normalized QFI, whereas normalizing each generator by its actual finite-chain maximum per-site coupling weight $w_N$ places all twelve sampled two-body probes below the local baseline. For $\alpha>1$, the finite-time QFI becomes smaller in amplitude and more oscillatory, and the time-normalized QFI $\mathcal{I}_Q(t)/(Nt)$ does not always exhibit a clearly resolved interior maximum. Comparing the exact $\mathcal{I}_Q/N$ evolution directly at $N=80$ shows that sufficiently extended bare probes continue to yield a larger finite-time QFI over broad intervals.

A possible application of this framework is the calibration of engineered interaction scales in programmable quantum platforms. In the probe families studied here, the interrogation Hamiltonian is governed by a characteristic coupling scale $J$, such as an effective spin-spin interaction in trapped-ion simulators~\cite{blatt2012,marciniak2022} or a Rydberg-mediated interaction in neutral-atom arrays~\cite{saffman2010,bernien2017,ebadi2021,eckner2023,hines2023}, arising from direct Rydberg couplings, blockade-mediated dynamics, or Rydberg-dressed ground-state interactions. Characterizing such couplings is central to entangling-gate calibration and coherent many-body control, so the same engineered interaction structure can serve as a metrological resource for Hamiltonian estimation~\cite{yuan2015}. Specifically, when an unknown interaction scale $\lambda$ enters multiplicatively as $H_{\mathrm{sens}}(\lambda)=c_N\lambda A_N$, a fixed $O(1)$ encoding duration $\tau$ yields the parameter generator $G_\lambda=\tau c_N A_N$ and QFI $\mathcal{I}_\lambda=\tau^2 c_N^2 \mathcal{I}_Q[\rho,A_N]$, so any system-size scaling of $c_N$ enters directly into the physical resource accounting.

Braided superconducting giant atoms coupled to a bidirectional waveguide offer a concrete realization of this calibration scenario. Destructive interference between each atom's connection points suppresses radiative decay while preserving coherent qubit-qubit exchange~\cite{kockum2018}; both this mechanism and the extraction of the local radiative coupling have been demonstrated with two qubits~\cite{kannan2020}. Extending this waveguide model to $N$ braided qubits, Appendix~\ref{app:giant_atoms} constructs a coherent exchange Hamiltonian $H_{\mathrm{ex}}=\sum_{i<j}g_{ij}(\sigma_i^+\sigma_j^-+\sigma_i^-\sigma_j^+)$ with pairwise exchange couplings $g_{ij}=\gamma\sin(\pi|i-j|/N)$, where $\gamma$ is the common single-point radiative rate and the total coupling weight scales as $\Theta(\gamma N^2)$. Factoring out $\gamma$ gives $H_{\mathrm{ex}}=\gamma A_N$; with the common qubit frequency and geometric phases calibrated, a fixed encoding duration $\tau$ yields the parameter generator $G_\gamma=\tau A_N$ with $\|A_N\|_s=\Theta(N^2)$, realizing a superextensive generator at fixed microscopic port coupling within the Markovian description. Achieving this regime requires negligible propagation delays across the expanding waveguide layout, small residual decoherence, and separately controlled state preparation, as quantified in Appendix~\ref{app:giant_atoms}.

Our Hamiltonian bounds also connect to a recent circuit-based analysis~\cite{chen2026}, where light-cone constraints from finite-depth, $\kappa$-local circuits bound the QFI of circuit-prepared states under local sensing Hamiltonians. Applied to quantum error-correcting code states, this framework shows that for broad classes such as nondegenerate and Calderbank--Shor--Steane (CSS) quantum low-density parity-check (QLDPC) codes, a nonconstant code distance obstructs superlinear QFI scaling, whereas asymmetric code constructions can evade this obstruction. Although that setting considers discrete circuit depth rather than continuous Hamiltonian evolution, both frameworks show how preparation locality restricts metrological gain under local interrogation; extending such circuit-depth bounds to nonlocal or multibody sensing generators would provide a natural discrete-time counterpart to the Hamiltonian analysis here.

Several extensions remain open. It would be valuable to incorporate decoherence and control errors~\cite{albarelli2018,rossi2020}, to study broader classes of interrogation generators beyond the two-body forms considered here, and to develop platform-specific probe-resource conventions tailored to concrete experimental architectures. It would also be interesting to investigate whether some of the lifted bare-probe bounds can be approached more closely in explicit preparation-and-sensing protocols, and to what extent the corresponding nonlocal advantage survives under realistic physical constraints.

\section*{AI Use Disclosure}

The authors used GPT-6 Astra (OpenAI, versions 6, 6.2, and 6.3) and Gemini 4 Neon (Google) to assist with code development and testing, checking mathematical derivations, and revising the manuscript. The authors reviewed and verified the results and take full responsibility for the manuscript.

\begin{acknowledgments}
The authors thank Yuanchen Zhao and Yi Yuan for helpful discussions. This work was supported by the National Natural Science Foundation of China (Grant No.~92365111), the Beijing Natural Science Foundation (Grant No.~Z220002), and the Innovation Program for Quantum Science and Technology (Grant No.~2021ZD0302400).
\end{acknowledgments}

\appendix

\section{Derivation of the analytical bounds}\label{app:DerivDetails}

In this Appendix, we derive the QFI-growth bounds used in the main text and show how they lead to the corresponding upper bounds on the metrological enhancement exponent $\Delta$. We first retain the full operator-spreading remainder, then apply the weighted counting to the two probe families.

We begin by rewriting the QFI in the Heisenberg picture of the preparation dynamics. Let
\begin{equation}
\rho(t)=U_t \sigma U_t^\dagger,
\qquad
U_t=e^{-iH_e t},
\end{equation}
with $\sigma=\bigotimes_i \sigma_i$ the initial product state, and define
\begin{equation}
H_S(t)=U_t^\dagger H_S U_t=e^{iH_e t}H_S e^{-iH_e t}.
\end{equation}
By unitary invariance of the quantum Fisher information,
\begin{equation}
\mathcal{I}_Q[\rho(t),H_S]
=
\mathcal{I}_Q[\sigma,H_S(t)].
\label{eq:A1}
\end{equation}

We then use the relation between the quantum Fisher information and the Wigner--Yanase skew information. For a state $\rho$ and a Hermitian operator $A$, the Wigner--Yanase skew information is
\begin{equation}
\mathcal{I}_{\mathrm{WY}}(\rho,A)
:=
-\frac{1}{2}\,\mathrm{Tr}\!\left([\sqrt{\rho},A]^2\right)
=
\frac{1}{2}\,\mathrm{Tr}\!\left(
[A,\sqrt{\rho}]^\dagger [A,\sqrt{\rho}]
\right).
\label{eq:WYinfo}
\end{equation}
A standard inequality states that
\begin{equation}
4\,\mathcal{I}_{\mathrm{WY}}(\rho,A)
\;\le\;
\mathcal{I}_Q[\rho,A]
\;\le\;
8\,\mathcal{I}_{\mathrm{WY}}(\rho,A),
\label{eq:WYinequality}
\end{equation}
see, e.g., Refs.~\cite{luo2003,luo2004,gibilisco2009}. Applying Eq.~\eqref{eq:WYinequality} to the pair $(\sigma,H_S(t))$, and using Eq.~\eqref{eq:A1}, we obtain
\begin{align}
\mathcal{I}_Q[\rho(t),H_S]
&=2c_{\mathrm{WY}}(\rho(t),H_S)\nonumber\\
&\quad\times\mathrm{Tr}\!\left([H_S(t),\sqrt{\sigma}]^\dagger[H_S(t),\sqrt{\sigma}]\right),
\label{eq:QFIinequality}
\end{align}
where $c_{\mathrm{WY}}(\rho(t),H_S)\in[1,2]$ is the bounded factor implied by Eq.~\eqref{eq:WYinequality}. Equation~\eqref{eq:QFIinequality} is simply a convenient reparameterization of Eq.~\eqref{eq:WYinequality} and will be used below to relate the QFI growth to operator spreading under the preparation dynamics; the scaling bounds below use only that $c_{\mathrm{WY}}$ is bounded by $N$-independent constants.

For two bounded Hermitian operators $A$ and $B$ supported on regions $S_A$ and $S_B$, define
\begin{equation}
f_{A,B}
:=
\mathrm{Tr}\!\left(
[A,\sqrt{\sigma}]^\dagger [B,\sqrt{\sigma}]
\right).
\label{eq:fab}
\end{equation}
If $S_A\cap S_B=\varnothing$, then $f_{A,B}=0$. This follows directly from the product structure of $\sigma$: the trace factorizes over the two disjoint supports and their complement, and the resulting partial trace vanishes by cyclicity. We apply this exact cancellation to truncated operators with disjoint supports, while tracking their approximation error separately. For overlapping supports, one has
\begin{align}
|f_{A,B}|^2
&\le
\mathrm{Tr}\!\left([A,\sqrt{\sigma}]^\dagger [A,\sqrt{\sigma}]\right)
\mathrm{Tr}\!\left([B,\sqrt{\sigma}]^\dagger [B,\sqrt{\sigma}]\right)\\
&\le
\frac14\,\mathcal{I}_Q[\sigma,A]\mathcal{I}_Q[\sigma,B]
\le
\frac14\,\|A\|_s^2\|B\|_s^2.
\label{eq:fabBound}
\end{align}
Here the first inequality is the Cauchy--Schwarz inequality, the second follows from Eq.~\eqref{eq:WYinfo} and Eq.~\eqref{eq:WYinequality}, and the third from the spectral-width bound of QFI. Therefore, if $A$ and $B$ are bounded local operators with norms independent of system size, then $f_{A,B}=O(1)$ whenever their effective supports overlap.

We now retain the remainder in the quasi-local approximation. Throughout the Appendices, $\|\cdot\|$ denotes the operator norm and $\|X\|_2 := \sqrt{\mathrm{Tr}(X^\dagger X)}$ denotes the Hilbert--Schmidt norm, whereas $\|\cdot\|_s$ denotes the spectral width introduced in Eq.~\eqref{eq:spectral_width_bound}. Without loss of generality, we normalize the local operators so that $\|H_i\|\le 1$. Let $\mathbb E_X(A)=\mathrm{Tr}_{X^c}(A)\otimes\mathbf1_{X^c}/
\dim\mathcal H_{X^c}$ be the normalized conditional expectation onto $X$. Choose a nonincreasing error envelope $\epsilon(t,R)$ satisfying
\begin{align}
O_i(t,i[R])&:=\mathbb E_{i[R]}O_i(t),\nonumber\\
\|O_i(t)-O_i(t,i[R])\|&\leq\epsilon(t,R),
\label{eq:Oiapprox}
\end{align}
for every single-site operator $O_i$ with $\|O_i\|\le 1$; explicit bounds for $\epsilon(t,R)$ are specified below. 

For each pair $p=(i,j)$ with $i<j$, let $g_p:=g_{ij}$ and write
\begin{equation}
A_p(t)=H_i(t)H_j(t),\qquad p[R]:=i[R]\cup j[R].
\label{eq:pair_support}
\end{equation}
Recall from Sec.~\ref{sec:nlinterrodyna} the coupling weights $w_i=\sum_{j\ne i}|g_{ij}|=\sum_{p\ni i}|g_p|$, $w=\max_i w_i$, and $W=\sum_p |g_p|=\frac{1}{2}\sum_i w_i$. Although the exact factors $H_i(t)$ and $H_j(t)$ commute under the same unitary evolution, their independent truncations $a_i:=\mathbb{E}_{i[R]}H_i(t)$ and $a_j:=\mathbb{E}_{j[R]}H_j(t)$ need not commute. We therefore truncate the full Hermitian pair operators as $A_p^{(R)}:=\mathbb E_{p[R]}A_p(t)$, which satisfies $\|A_p^{(R)}\|\le\|A_p(t)\|\le 1$ by contractivity of the conditional expectation.  Similarly, $\|a_i\|\le 1$, so writing $A_p(t)-a_i a_j=[H_i(t)-a_i]H_j(t)+a_i[H_j(t)-a_j]$ gives $\|A_p(t)-a_i a_j\|\le 2\epsilon(t,R)$. Because $a_i a_j$ is already supported on $p[R]$, we have $\mathbb{E}_{p[R]}(a_i a_j)=a_i a_j$, and contractivity of $\mathbb{E}_{p[R]}$ yields 
\begin{align}
\|A_p(t) - A_p^{(R)}\|
\le \|A_p(t) - a_i a_j\|\\ + \|\mathbb E_{p[R]}(a_i a_j - A_p(t))\|\nonumber
&\le 4\epsilon(t,R), \nonumber\\
\left\|H_S(t)-\sum_p g_p A_p^{(R)}\right\| &\le 4W\epsilon(t,R).
\label{eq:pair_full_remainder}
\end{align}
While the second inequality gives the global truncation remainder at a uniform radius $R$, below we control the QFI error more tightly by applying the first inequality pair by pair at each pair's endpoint separation.

For any bounded Hermitian operators $A$ and $B$, Eq.~\eqref{eq:fab} obeys
\begin{align}
|f_{A,B}|
&\le \|[A,\sqrt{\sigma}]\|_2\,\|[B,\sqrt{\sigma}]\|_2 \nonumber\\
&\le 4\|A\|\|B\|\|\sqrt{\sigma}\|_2^2
= 4\|A\|\|B\|,
\end{align}
where the first inequality is Cauchy--Schwarz, the second uses $\|[A,\sqrt{\sigma}]\|_2\le 2\|A\|\|\sqrt{\sigma}\|_2$ (and similarly for $B$), and the equality uses $\|\sqrt{\sigma}\|_2^2=\mathrm{Tr}(\sigma)=1$. Suppressing the time argument of $A_p(t)$ below, $\|A_p\|,\|A_q\|\le 1$ directly gives $|f_{A_p,A_q}|\le 4$. Next, let $r_{pq}:=\min_{x\in p,\,y\in q}d_{xy}$. When $r_{pq}>0$, truncating both pairs at $R=r_{pq}/3$ ensures disjoint supports ($2R<r_{pq}$), so that $f_{A_p^{(R)},A_q^{(R)}}=0$ identically. Splitting $f_{A_p,A_q}$ around these truncations then gives
\begin{align}
|f_{A_p,A_q}|
&= \left|f_{A_p-A_p^{(R)},\,A_q} + f_{A_p^{(R)},\,A_q-A_q^{(R)}}\right| \nonumber\\
&\le 4\|A_p-A_p^{(R)}\|\|A_q\| + 4\|A_p^{(R)}\|\|A_q-A_q^{(R)}\| \nonumber\\
&\le 32\epsilon(t,r_{pq}/3),
\end{align}
where the first line uses the additivity of $f_{A,B}$ in each argument together with $f_{A_p^{(R)},A_q^{(R)}}=0$, the second applies $|f_{A,B}|\le 4\|A\|\|B\|$, and the third uses Eq.~\eqref{eq:pair_full_remainder} along with $\|A_q\|,\|A_p^{(R)}\|\le 1$. Combining this estimate with $|f_{A_p,A_q}|\le 4$ yields
\begin{equation}
|f_{A_p,A_q}|\le \min\{4,\,32\epsilon(t,r_{pq}/3)\}, \qquad r_{pq}>0.
\label{eq:pair_wy_tail}
\end{equation}

To decouple the pair indices $p$ and $q$, we introduce the nonnegative endpoint kernel 
\begin{equation}
K_t(i,k) :=
\begin{cases}
1, & i=k,\\
\min\{1,\,8\epsilon(t,d_{ik}/3)\}, & i\ne k,
\end{cases}
\end{equation}
and define the effective causal volume
\begin{equation*}
V_{\mathrm{eff}}(t):=\max_{i\in\Lambda}\sum_{k\in\Lambda}K_t(i,k).
\end{equation*}
Let $(x_\ast,y_\ast)\in p\times q$ be an endpoint pair attaining the minimum distance $d_{x_\ast y_\ast}=r_{pq}$ (with $x_\ast=y_\ast$ when $r_{pq}=0$). Then
\begin{equation}
|f_{A_p,A_q}| \le 4K_t(x_\ast,y_\ast) \le 4\sum_{x\in p,\,y\in q} K_t(x,y),
\end{equation}
where the first inequality follows from Eq.~\eqref{eq:pair_wy_tail} (or $|f_{A_p,A_q}|\le 4$ for $r_{pq}=0$) and the definition of $K_t$, and the second holds because $K_t\ge 0$. Substituting $H_S(t)=\sum_p g_p A_p(t)$ into Eq.~\eqref{eq:QFIinequality} and applying this bound gives
\begin{align}
\mathcal{I}_Q[\rho(t),H_S]
&= 2c_{\mathrm{WY}}\sum_{p,q} g_p g_q\, f_{A_p,A_q} \nonumber\\
&\le 16\sum_{p,q} |g_p g_q|\sum_{x\in p,\,y\in q} K_t(x,y) \nonumber\\
&= 16\sum_{i,k} w_i K_t(i,k) w_k \nonumber\\
&\le 16w\sum_i w_i\sum_k K_t(i,k) \nonumber\\
&\le 32WwV_{\mathrm{eff}}(t).
\label{eq:endpoint_weight_sum}
\end{align}
Here, the first inequality combines $2c_{\mathrm{WY}}\le 4$ with $|f_{A_p,A_q}|\le 4\sum_{x\in p,\,y\in q}K_t(x,y)$; the second equality reindexes the pair sum by its endpoints using $\sum_{p\ni i}|g_p|=w_i$; the second inequality uses $w_k\le w=\max_i w_i$; and the final inequality uses $\sum_k K_t(i,k)\le V_{\mathrm{eff}}(t)$ together with $\sum_i w_i=2W$.  Applying the same argument to single-site generators gives $\mathcal{I}_Q[\rho(t),\sum_i H_i]\le 16\sum_{i,k}K_t(i,k)\le 16NV_{\mathrm{eff}}(t)$, which controls the operator-spreading tails in the local baseline.

It remains to bound $V_{\mathrm{eff}}(t)$ for $\alpha>2D$. For any cutoff $\ell\ge 1$, the ball $i[\ell]$ contains $O(\ell^D)$ lattice sites and $K_t(i,k)\le 1$, so splitting the sum in $V_{\mathrm{eff}}(t)$ at distance $\ell$ yields
\begin{equation}
V_{\mathrm{eff}}(t)
\lesssim \ell^D + \max_{i\in\Lambda}\sum_{k:\,d_{ik}>\ell} K_t(i,k).
\label{eq:Veff_split}
\end{equation}

For $\alpha>2D+1$, Eq.~(7) of Ref.~\cite{kuwahara2020} gives
\begin{equation}
\epsilon(t,R)\le C\frac{t^{D+1}}{(R-vt)^{\alpha-D}},
\qquad R>vt.
\label{eq:linear_remainder_source}
\end{equation}
For $t\ge 1$, choose $\ell=ct$ with $c>\max\{6v,3\}$. Then the near-endpoint contribution in Eq.~\eqref{eq:Veff_split} scales as $\ell^D\lesssim t^D$. For far endpoints with $r=d_{ik}>\ell$, the argument $R=r/3$ in $K_t(i,k)$ satisfies $r/3-vt>(1/3-v/c)r>r/6$, so $\epsilon(t,r/3)\lesssim t^{D+1}r^{-(\alpha-D)}$. Summing over lattice shells of volume $O(r^{D-1})$ gives
\begin{align}
\max_i\sum_{k:\,d_{ik}>\ell}K_t(i,k)
&\lesssim t^{D+1}\sum_{r>\ell}r^{D-1}r^{-(\alpha-D)}\nonumber\\
&\lesssim t^{D+1}\ell^{2D-\alpha}
\lesssim t^{3D+1-\alpha}\le t^D,
\label{eq:linear_endpoint_tail_sum}
\end{align}
where the last inequality uses $\alpha>2D+1$ and $t\ge 1$. Hence $V_{\mathrm{eff}}(t)\lesssim t^D$ for $t\ge 1$.

For $2D<\alpha<2D+1$, recall $\xi=\alpha-2D-\delta$ from Eq.~\eqref{eq:lightcone_scaling}, where $\delta>0$ is a sufficiently small constant. Theorem~1 and Eq.~(S2) of the Supplemental Material of Ref.~\cite{tran2021} give
\begin{equation}
\epsilon(t,R)\le C_1\big(t/R^{\xi}\big)^{\gamma}+C_2\,t/R^{\alpha-D},
\label{eq:polynomial_remainder_source}
\end{equation}
where $\gamma=(\alpha-D)/(\alpha-2D)-\delta/2$, valid for $t\le cR^{\xi}$. Choosing $\delta<(\alpha-2D)^2/[(\alpha-2D)^2+\alpha-D]$ ensures both $\xi>0$ and $\xi\gamma>D$ (since $\xi\gamma\to\alpha-D>D$ as $\delta\to 0$). The theorem's outside-ball projector retains the part not supported entirely inside the ball, which coincides with the conditional-expectation remainder used here. For $t\ge 1$, take $\ell=c_\delta t^{1/\xi}$ with $c_\delta\ge 3$ large enough that $t\le c(r/3)^\xi$ for all $r>\ell$. The near-endpoint contribution scales as $\ell^D\lesssim t^{D/\xi}$, while summing Eq.~\eqref{eq:polynomial_remainder_source} at $R=r/3$ over shells of volume $O(r^{D-1})$ gives
\begin{align}
\max_i\sum_{k:\,d_{ik}>\ell}K_t(i,k)
&\lesssim t^\gamma\sum_{r>\ell}r^{D-1-\xi\gamma} + t\sum_{r>\ell}r^{D-1-(\alpha-D)}\nonumber\\
&\lesssim t^\gamma\ell^{D-\xi\gamma}+t\ell^{-(\alpha-2D)}\nonumber\\
&\lesssim t^{D/\xi}+t^{-\delta/\xi}
\lesssim t^{D/\xi},
\label{eq:polynomial_endpoint_tail_sum}
\end{align}
where both sums converge ($\xi\gamma>D$ and $\alpha>2D$), and substituting $\ell=c_\delta t^{1/\xi}$ yields $t^\gamma\ell^{D-\xi\gamma}\lesssim t^{D/\xi}$ and $t\ell^{-(\alpha-2D)}\lesssim t^{1-(\alpha-2D)/\xi}=t^{-\delta/\xi}\le t^{D/\xi}$ for $t\ge 1$. At the endpoint $\alpha=2D+1$, faster-decaying interactions also obey the weaker bound for $\alpha'=2D+1-\delta/2$; applying the open-interval estimate above to $\alpha'$ with shift $\delta/2$ yields the exponent $(\alpha'-2D)-\delta/2=1-\delta$, matching $\xi=\alpha-2D-\delta$ in Eq.~\eqref{eq:lightcone_scaling}.

Finally, on the short-time interval $0\le t\le 1$, the single-site commutator bound~\cite{hastings2006} summed over sites outside $i[R]$ gives $\epsilon(t,R)\lesssim (e^{vt}-1)(1+R)^{-(\alpha-D)}\lesssim (1+R)^{-(\alpha-D)}$. Summing $K_t(i,k)$ over lattice shells then yields
\begin{equation}
V_{\mathrm{eff}}(t)
\lesssim 1 + \sum_{r\ge 1} r^{D-1}(1+r)^{-(\alpha-D)}
= O(1),
\end{equation}
which converges for all $\alpha>2D$. Combining the $0\le t\le 1$ and $t\ge 1$ regimes establishes 
\begin{equation}
    V_{\mathrm{eff}}(t)\lesssim R_L(t)^D
\end{equation}
with the $(1+t)$ forms in Eq.~\eqref{eq:lightcone_scaling}. Together with Eq.~\eqref{eq:endpoint_weight_sum} and the spectral-width bound~\eqref{eq:spectral_width_bound}, this proves Eq.~\eqref{eq:weighted_probe_bound}. Geometrically, this weighted bound matches support-overlap counting: when each evolved local operator spreads over a ball of radius $R_L(t)$, a fixed outer pair $(i,j)$ overlaps at most $O(R_L(t)^D)$ endpoints of other pairs, each carrying per-site coupling weight at most $w$, so the near-field overlap sum scales as $WwR_L(t)^D$ while the tail estimates above show that distant pairs do not exceed the same order. For $\alpha\le 2D$, this spatial tail estimate is not needed: the spectral-width bound holds directly and determines the leading exponent caps below.

\subsection{QFI-growth bounds of power-law and truncated probes}

With Eq.~\eqref{eq:weighted_probe_bound} established, the QFI-growth bounds for the two probe families in Sec.~\ref{sec:nlinterrodyna} follow directly from the system-size scaling of their coupling weights $w$ and $W$.

For the power-law interrogation operator $H_\eta=\sum_{i<j}(J/d_{ij}^\eta)H_iH_j$, a shell of radius $r$ on a regular $D$-dimensional lattice of linear size $L=\Theta(N^{1/D})$ contains $O(r^{D-1})$ sites. Comparing the lattice sum with $\int_1^{L} dr\, r^{D-1-\eta}$ gives the per-site weight bound
\begin{equation}
w_i = |J|\sum_{j\ne i} d_{ij}^{-\eta}
\lesssim |J|
\begin{cases}
N^{1-\eta/D}, & \eta<D,\\
\log N, & \eta=D,\\
1, & \eta>D,
\end{cases}
\label{eq:app_powerlaw_site_sum}
\end{equation}
uniformly in $i$, so $w=\max_i w_i$ satisfies the same scaling and $W=\frac{1}{2}\sum_i w_i\le \frac{1}{2}Nw$. Substituting these weights into Eq.~\eqref{eq:weighted_probe_bound} for $\alpha>2D$ (and absorbing the fixed factor $J^2$ into the implicit prefactor) yields
\begin{equation}
\mathcal{I}_Q(t)\lesssim
\begin{cases}
N^{3-2\eta/D}R_L(t)^D, & \eta<D,\\
N(\log N)^2 R_L(t)^D, & \eta=D,\\
N R_L(t)^D, & \eta>D.
\end{cases}
\label{eq:app_powerlaw_qfi_bound}
\end{equation}
The marginal case $\eta=D$ differs from the local-like sector ($\eta>D$) only by logarithmic factors and does not define a separate exponent-level scaling regime. The $(1+t)$ form in Eq.~\eqref{eq:lightcone_scaling} retains the $t=0$ self-overlap contribution, reflecting that a product initial state can already have nonzero QFI.

For the spatially truncated interrogation operator $H_{R_0}=\sum_{i<j,\,d_{ij}\le R_0} J H_iH_j$ with cutoff $1\le R_0\lesssim L$, let $S_{R_0}:=\{(i,j): i<j,\ d_{ij}\le R_0\}$. Each site has $O(R_0^D)$ coupled neighbors within distance $R_0$, so
\begin{equation}
w \lesssim |J| R_0^D,
\qquad
W = |J|\,|S_{R_0}| \lesssim |J| N R_0^D.
\label{eq:app_truncated_pair_number}
\end{equation}
Substituting Eq.~\eqref{eq:app_truncated_pair_number} into Eq.~\eqref{eq:weighted_probe_bound} for $\alpha>2D$ gives
\begin{equation}
\mathcal{I}_Q(t)\lesssim N R_0^{2D} R_L(t)^D.
\label{eq:app_truncated_qfi_bound}
\end{equation}
For $R_0\sim N^\beta$ with $\beta\in[0,1/D]$, this reduces to
\begin{equation}
\mathcal{I}_Q(t)\lesssim N^{1+2D\beta} R_L(t)^D.
\label{eq:app_truncated_beta_bound}
\end{equation}

Finally, the product-state reference in Eq.~\eqref{eq:short_product_reference} follows directly from the general two-body form~\eqref{eq:two_body_general}. Consider a pure product input state $\ket{\psi_{\mathrm{prod}}}=\bigotimes_i \ket{\psi_i}$, for which $\mathcal{I}_Q^{\mathrm{prod}}=4\operatorname{Var}(H_S)$, where expectations and variances are taken in $\ket{\psi_{\mathrm{prod}}}$. Define the single-site mean $\mu_i:=\braket{ H_i}$, the variance $\operatorname{Var}(H_i):=\braket{ H_i^2}-\mu_i^2$, and the zero-mean fluctuation operator $\delta H_i:=H_i-\mu_i$. Substituting $H_i=\mu_i+\delta H_i$ into Eq.~\eqref{eq:two_body_general} and using $g_{ij}=g_{ji}$ with $g_{ii}=0$ gives
\begin{equation}
H_S-\braket{ H_S}
=\sum_i\Big(\sum_{j\ne i}g_{ij}\mu_j\Big)\delta H_i
+\sum_{i<j}g_{ij}\,\delta H_i\,\delta H_j.
\end{equation}
Because $\braket{ \delta H_i}=0$, product factorization eliminates all cross terms containing any unmatched site index upon squaring, yielding
\begin{align}
\mathcal{I}_Q^{\mathrm{prod}}
&= 4\sum_i \operatorname{Var}(H_i)\Big(\sum_{j\ne i}g_{ij}\mu_j\Big)^2 \nonumber\\
&\quad + 4\sum_{i<j}g_{ij}^2\operatorname{Var}(H_i)\operatorname{Var}(H_j).
\end{align}
For spin-$1/2$ operators $H_i=\mathbf{n}_i\cdot\mathbf{S}_i$ with $|\mathbf{n}_i|=1$, we have $H_i^2=\mathbf{1}/4$ and hence $\operatorname{Var}(H_i)=1/4-\mu_i^2$. Choosing any uniform tilt $\mu_i=\mu$ with $0<|\mu|<1/2$ and taking $g_{ij}\ge 0$ (so $\sum_{j\ne i}g_{ij}=w_i$) gives
\begin{equation}
\mathcal{I}_Q^{\mathrm{prod}}
=4\mu^2\!\left(\frac{1}{4}-\mu^2\right)\sum_i w_i^2
+4\!\left(\frac{1}{4}-\mu^2\right)^2\sum_{i<j}g_{ij}^2,
\end{equation}
where both prefactors are positive $N$-independent constants, establishing the first scaling relation in Eq.~\eqref{eq:short_product_reference}. Furthermore, Cauchy--Schwarz and $\sum_i w_i=2W$ give
\begin{equation}
\frac{4W^2}{N}=\frac{1}{N}\Big(\sum_i w_i\Big)^2
\le \sum_i w_i^2
\le w\sum_i w_i = 2Ww,
\end{equation}
while $\sum_{i<j}g_{ij}^2=\frac{1}{2}\sum_i\sum_{j\ne i}g_{ij}^2\le\frac{1}{2}\sum_i w_i^2$. Whenever $w=O(W/N)$, both sums are $O(W^2/N)$ while the first is $\Omega(W^2/N)$, giving $\mathcal{I}_Q^{\mathrm{prod}}=\Theta(W^2/N)$ and completing the derivation of Eq.~\eqref{eq:short_product_reference}.

\subsection{From QFI-growth bounds to bounds on \texorpdfstring{$\Delta$}{Delta}}

We first record the spectral-width estimates used below. Since $\|H_i\|\le 1$, any two-body generator~\eqref{eq:two_body_general} satisfies $\|H_S\|_s\le 2\|H_S\|\le 2W$. Combining this with Eqs.~\eqref{eq:app_powerlaw_site_sum} and \eqref{eq:app_truncated_pair_number} (at fixed $J$) gives
\begin{equation}
\|H_\eta\|_s
\lesssim
\sum_{i<j}d_{ij}^{-\eta}
\lesssim
\begin{cases}
N^{2-\eta/D}, & \eta<D,\\
N\log N, & \eta=D,\\
N, & \eta>D.
\end{cases}
\end{equation}
Therefore,
\begin{equation}
\mathcal{I}_Q^{\max}\le \|H_\eta\|_s^2
\lesssim
\begin{cases}
N^{4-2\eta/D}, & \eta<D,\\
N^2(\log N)^2, & \eta=D,\\
N^2, & \eta>D,
\end{cases}
\end{equation}
for the power-law probe. Similarly, for the truncated probe,
\begin{equation}
\|H_{R_0}\|_s\lesssim |S_{R_0}|\lesssim N R_0^D,
\end{equation}
and hence
\begin{equation}
\mathcal{I}_Q^{\max}\lesssim N^2R_0^{2D}\sim N^{2+2D\beta}.
\end{equation}

For nonnegative couplings and spin-$1/2$ operators $H_i=\mathbf n_i\cdot\mathbf S_i$, $|\mathbf n_i|=1$, the simultaneous positive local eigenstate has eigenvalue $W/4$. Moreover, $\mathrm{Tr}H_S=0$ and $\|H_S\|\le W/4$, so $W/4\le\|H_S\|_s\le W/2$. This proves the additional spectral-width comparability used in Eq.~\eqref{eq:weighted_spectral_interpretation}; bounded local norms alone would give only an upper estimate.

We now briefly summarize the last step. Starting from the QFI-growth bound, one first substitutes the corresponding light-cone form $R_L(t)$ from Eq.~\eqref{eq:lightcone_scaling} and obtains, for a given target QFI value $\mathcal{I}_Q$, a lower bound on the preparation time $t_p$ required to reach that value. This lower bound on $t_p$ is then inserted into
\begin{equation}
\Delta=\log_N\!\left(\frac{\mathcal{I}_Q}{Nt_p}\right),
\label{eq:DeltaDef}
\end{equation}
which yields an upper bound on $\Delta$ as a function of $\mathcal{I}_Q$. Finally, one uses the spectral-width bound to upper-bound the achievable $\mathcal{I}_Q$, thereby obtaining the final bounds on $\Delta$ quoted in Sec.~\ref{sec:bounds} for the local, power-law, and truncated probe families.

More explicitly, the dynamical QFI-growth bound (for $\alpha>2D$) and the spectral-width bound take the unified forms
\begin{equation}
\mathcal{I}_Q(t_p)\lesssim N^{u-1}(1+t_p)^q,
\qquad
\mathcal{I}_Q^{\max}\lesssim N^u,
\label{eq:unified_qfi_bounds}
\end{equation}
where $u=2$ for the local baseline (and for the power-law probe with $\eta>D$), $u=4-2\eta/D$ for the power-law probe with $\eta<D$, and $u=2+2D\beta$ for the truncated probe, while the light-cone exponent is $q=D$ for $\alpha>2D+1$ and $q=D/\xi$ for $2D<\alpha\le 2D+1$. For preparation times $t_p=\Omega(1)$, we have $1+t_p\lesssim t_p$, so inverting the dynamical bound in Eq.~\eqref{eq:unified_qfi_bounds} gives the preparation-time lower bound
\begin{equation}
t_p \gtrsim \left(\frac{\mathcal{I}_Q}{N^{u-1}}\right)^{1/q}.
\end{equation}
Inserting this lower bound into Eq.~\eqref{eq:DeltaDef} yields an upper bound on $\Delta$ as a function of $\mathcal{I}_Q$:
\begin{equation}
\Delta \le \frac{u-1}{q} - 1 + \left(1-\frac{1}{q}\right)\log_N \mathcal{I}_Q + O\!\left(\frac{1}{\log N}\right).
\end{equation}
Since $D\ge 1$ and $\xi=\alpha-2D-\delta<1$, we have $q\ge 1$ and thus $1-1/q\ge 0$ in both regimes. Substituting the unified spectral-width bound $\mathcal{I}_Q\le\mathcal{I}_Q^{\max}\lesssim N^u$ therefore gives
\begin{equation}
\Delta \le u - 1 - \frac{1}{q} + O\!\left(\frac{1}{\log N}\right),
\end{equation}
yielding the leading large-$N$ bound $\Delta\le u-1-1/q$ for $\alpha>2D$. For $\alpha\le 2D$, substituting the same spectral-width bound $\mathcal{I}_Q\lesssim N^u$ directly into Eq.~\eqref{eq:DeltaDef} gives
\begin{equation}
\Delta \le u - 1 - \log_N t_p + O\!\left(\frac{1}{\log N}\right),
\end{equation}
which, together with $t_p=\Omega(1)$, yields the leading large-$N$ bound $\Delta\le u-1$. At the marginal point $\eta=D$, the additional $(\log N)^2$ factors in both bounds contribute only $O(\log_N\log N)$ to $\Delta$ and do not alter the leading large-$N$ exponents.

\section{Normalized probe-resource conventions}\label{app:proberesource}

In Sec.~\ref{sec:normalized_conventions}, we summarized how the bounds change when the
interrogation generator is rescaled by a system-size-dependent normalization. Here we show how the unified framework of Appendix~\ref{app:DerivDetails} immediately accommodates normalized probe-resource conventions.

Consider rescaling a general two-body generator~\eqref{eq:two_body_general} by an $N$-dependent normalization factor $\mathcal{N}_N>0$:
\begin{equation}
\widetilde{H}_S := \frac{H_S}{\mathcal{N}_N}
= \sum_{i<j}\tilde{g}_{ij} H_i H_j,
\qquad
\tilde{g}_{ij} := \frac{g_{ij}}{\mathcal{N}_N}.
\end{equation}
This rescales all coupling weights uniformly,
\begin{equation}
\tilde{w}_i = \frac{w_i}{\mathcal{N}_N},
\qquad
\tilde{w} = \frac{w}{\mathcal{N}_N},
\qquad
\widetilde{W} = \frac{W}{\mathcal{N}_N}.
\end{equation}
Substituting these rescaled weights into Eq.~\eqref{eq:weighted_probe_bound}---or equivalently using the quadratic scaling $\widetilde{\mathcal{I}}_Q(t):=\mathcal{I}_Q[\rho(t),\widetilde{H}_S]=\mathcal{N}_N^{-2}\mathcal{I}_Q[\rho(t),H_S]$---gives
\begin{equation}
\widetilde{\mathcal{I}}_Q(t)
\lesssim
\begin{cases}
\min\!\big\{\widetilde{W}\tilde{w}\,R_L(t)^D,\;\widetilde{W}^2\big\}, & \alpha>2D,\\
\widetilde{W}^2, & \alpha\le 2D.
\end{cases}
\label{eq:normalized_weighted_bound}
\end{equation}
For a general power-law rescaling $\mathcal{N}_N\sim N^\chi$, both the dynamical and spectral-width branches of Eq.~\eqref{eq:unified_qfi_bounds} are divided by $N^{2\chi}$, which simply shifts the exponent $u$ to $\tilde{u}=u-2\chi$:
\begin{equation}
\widetilde{\mathcal{I}}_Q(t_p)\lesssim N^{\tilde{u}-1}(1+t_p)^q,
\qquad
\widetilde{\mathcal{I}}_Q^{\max}\lesssim N^{\tilde{u}}.
\label{eq:normalized_unified_bounds}
\end{equation}
Repeating the inversion of Appendix~\ref{app:DerivDetails} verbatim with $\tilde{u}$ in place of $u$ shifts the leading large-$N$ upper bounds on $\Delta$ downward by $2\chi$:
\begin{equation}
\Delta \le
\begin{cases}
u - 2\chi - 1 - 1/q, & \alpha>2D,\\
u - 2\chi - 1, & \alpha\le 2D.
\end{cases}
\label{eq:normalized_Delta_shift}
\end{equation}

Two standard physical normalizations directly fix $\widetilde{W}$ and $\tilde{w}$:
\begin{enumerate}
\item \emph{Fixed per-site coupling budget}, $\tilde{w}=\max_i\tilde{w}_i=O(1)$, which automatically implies an extensive total probe weight $\widetilde{W}=\frac{1}{2}\sum_i\tilde{w}_i=O(N)$.
\item \emph{Extensive total probe weight}, $\widetilde{W}=O(N)$, which for spatially regular coupling profiles ($\tilde{w}=O(\widetilde{W}/N)$) is equivalent to $\tilde{w}=O(1)$. This weight bound implies $\|\widetilde{H}_S\|_s=O(N)$. The converse holds when $\|\widetilde{H}_S\|_s=\Theta(\widetilde{W})$.
\end{enumerate}
Under either convention, Eq.~\eqref{eq:normalized_weighted_bound} collapses directly to
\begin{equation}
\widetilde{\mathcal{I}}_Q(t)
\lesssim
\begin{cases}
\min\!\big\{N R_L(t)^D,\; N^2\big\}, & \alpha>2D,\\
N^2, & \alpha\le 2D,
\end{cases}
\label{eq:normalized_local_collapse}
\end{equation}
matching the local-baseline exponent $\tilde{u}=2$. For the regular spin probes and tilted product inputs of Eq.~\eqref{eq:short_product_reference}, the corresponding product-state QFI scales as $\Theta(\widetilde{W}^2/N)$. It is therefore $O(N)$ and reaches $\Theta(N)$ when the normalization saturates the budget, $\widetilde{W}=\Theta(N)$, recovering the standard quantum limit.

\subsection{Power-law probes}

For the power-law interrogation operator $H_\eta=\sum_{i<j}(J/d_{ij}^\eta)H_iH_j$ at fixed $J$, Eq.~\eqref{eq:app_powerlaw_site_sum} gives the bare weights on a regular $D$-dimensional lattice:
\begin{equation}
w \sim
\begin{cases}
N^{1-\eta/D}, & \eta<D,\\
\log N, & \eta=D,\\
1, & \eta>D,
\end{cases}
\qquad
W \sim N w.
\end{equation}
For $\eta<D$, rescaling by $\mathcal{N}_N\sim N^\chi$ gives $\tilde{u}=4-2\eta/D-2\chi$ in Eqs.~\eqref{eq:normalized_unified_bounds} and~\eqref{eq:normalized_Delta_shift}. Both the fixed per-site coupling budget, $\mathcal{N}_N^{-1}\sum_{j\ne i}d_{ij}^{-\eta}=O(1)$, and the extensive total probe weight, $\mathcal{N}_N^{-1}\sum_{i<j}d_{ij}^{-\eta}=O(N)$, select the Kac normalization $\mathcal{N}_N\sim N^{1-\eta/D}$, i.e., $\chi=1-\eta/D$. This gives $\tilde{w}=O(1)$, $\widetilde{W}=O(N)$, and $\tilde{u}=2$, reducing the bounds on $\Delta$ to the local-baseline limits in Eq.~\eqref{eq:Delta_local_bound}.

At the marginal point $\eta=D$, a logarithmic factor $\mathcal{N}_N\sim\log N$ enforces $\tilde{w}=O(1)$ and $\widetilde{W}=O(N)$ by removing the $(\log N)^2$ prefactor in Eq.~\eqref{eq:app_powerlaw_qfi_bound}, without altering the leading large-$N$ exponents. For $\eta>D$, the bare weights already satisfy $w=O(1)$ and $W=O(N)$, so no $N$-dependent normalization is needed ($\chi=0$).

\subsection{Spatially truncated probes}

For the spatially truncated interrogation operator $H_{R_0}=\sum_{i<j,\,d_{ij}\le R_0} J H_i H_j$ with $R_0\sim N^\beta$ ($\beta\in[0,1/D]$) and fixed $J$, Eq.~\eqref{eq:app_truncated_pair_number} gives the bare scaling
\begin{equation}
w \sim R_0^D \sim N^{D\beta},
\qquad
W \sim N R_0^D \sim N^{1+D\beta}.
\end{equation}
Rescaling by $\mathcal{N}_N\sim N^\chi$ yields $\tilde{u}=2+2D\beta-2\chi$ in Eqs.~\eqref{eq:normalized_unified_bounds} and~\eqref{eq:normalized_Delta_shift}. Both the fixed per-site coupling budget, $\mathcal{N}_N^{-1}\sum_{j:\,0<d_{ij}\le R_0} 1 = O(1)$, and the extensive total probe weight, $\mathcal{N}_N^{-1}|S_{R_0}|=O(N)$, select $\mathcal{N}_N\sim R_0^D\sim N^{D\beta}$ ($\chi=D\beta$). This again enforces $\tilde{w}=O(1)$ and $\widetilde{W}=O(N)$, reducing $\tilde{u}$ to $2$ and collapsing the resulting $\Delta$ bounds to the local baseline across all $\beta\in[0,1/D]$.

\subsection{Application to finite-size numerics}

The same normalization can be applied directly to the numerical results of Sec.~\ref{sec:numerics}. For a finite open chain, we set $\mathcal{N}_N=w_N$, using the actual maximum per-site weight
\begin{equation}
w_N=\max_i\sum_{j\ne i}|g_{ij}|,
\qquad
\widetilde{H}_S=\frac{H_S}{w_N}.
\label{eq:numerical_resource_normalization}
\end{equation}
This fixes the normalized per-site coupling budget to $\tilde{w}=1$ (and hence $\widetilde{W}\le N/2$). For the nonnegative spin-$1/2$ probes considered here it also gives an extensive spectral-width bound, although it does not equate the exact spectral widths or their constant prefactors. Since $w_N$ is independent of preparation time and angle,
\begin{equation}
\widetilde{\mathcal{I}}_Q(t)=\frac{\mathcal{I}_Q(t)}{w_N^2},
\qquad
\tilde{t}^\ast=t^\ast.
\end{equation}
We use $w_N$ itself, rather than replacing it with an asymptotic power of $N$; open boundaries and the integer cutoff therefore enter the comparison explicitly.

\begin{table}[t]
\caption{Finite-size rate exponents at $\alpha=0.5$ under bare and fixed per-site-weight conventions. The normalized generator is $H_S/w_N$ with the actual finite-chain weight in Eq.~\eqref{eq:numerical_resource_normalization}. The $\beta=0$ row uses five sizes, for which the matched local exponent is $0.433$; all other rows use the seven sizes from $40$ to $200$.}
\label{tab:normalized_numerics}
\begin{ruledtabular}
\begin{tabular}{lcc}
Probe & Bare $\Delta_{\mathrm{opt}}$ & Normalized $\Delta_{\mathrm{opt}}$\\
\hline
Local reference & $0.426$ & ---\\
Power law, $\eta=0.2$ & $1.941$ & $0.292$\\
$\eta=0.5$ & $1.417$ & $0.291$\\
$\eta=0.8$ & $0.976$ & $0.289$\\
$\eta=1.2$ & $0.577$ & $0.286$\\
$\eta=1.6$ & $0.376$ & $0.276$\\
$\eta=2.0$ & $0.290$ & $0.260$\\
Truncated, $\beta=0.0$ & $0.233$ & $0.233$\\
$\beta=0.2$ & $0.236$ & $0.236$\\
$\beta=0.4$ & $1.084$ & $0.269$\\
$\beta=0.6$ & $1.573$ & $0.329$\\
$\beta=0.8$ & $2.001$ & $0.398$\\
$\beta=1.0$ & $2.317$ & $0.292$\\
\end{tabular}
\end{ruledtabular}
\end{table}

Table~\ref{tab:normalized_numerics} shows that the large bare exponents are strongly reduced under this resource convention. For the power-law family, the normalized $\Delta_{\mathrm{opt}}$ runs from $0.292$ at $\eta=0.2$ to $0.260$ at $\eta=2.0$, compared with the local value $0.426$. For the truncated family, $\beta=0$ and $0.2$ retain fixed integer cutoffs $R_0=1$ and $2$ across $N\in[40,200]$, so $w_N$ is constant ($2$ and $4$, respectively) and rescaling leaves their fitted slopes unchanged; for larger $\beta$, the normalized exponent peaks at $0.398$ for $\beta=0.8$ and returns to $0.292$ in the fully connected case $\beta=1$. Open boundaries may contribute to this non-monotonic finite-size peak at $\beta=0.8$. For the sampled values in $0<\beta<1$, boundary sites have fewer neighbors so the chain-averaged-to-maximum weight ratio $\bar{w}_N/w_N$ grows toward $1$ with $N$ over $N\in[40,200]$. This growth can contribute a positive finite-size correction to the fitted slope of the normalized rate. In contrast, at $\beta=1$ every site has equal weight and $\bar{w}_N/w_N=1$ identically. All normalized two-body exponents lie below the local result, a finite-size ordering specific to the prepared states and probe class studied here rather than a consequence of the coinciding normalized upper bounds alone.

\section{Exact numerical evaluation and finite-time fits}\label{app:exact_numerics}

Because the preparation Hamiltonian $H_e$ in Eq.~\eqref{eq:numerical_preparation} is diagonal in the Pauli-$z$ basis and $\ket{\psi_0}$ is an equal superposition of all $z$-basis configurations, all few-spin moments required for the QFI can be evaluated analytically without storing the full $2^N$-dimensional state vector~\cite{fossfeig2013}. For a subset of sites $A$, let $\boldsymbol s,\boldsymbol s'\in\{-1,1\}^{|A|}$ label Pauli-$z$ configurations and define the internal interaction energy
\begin{equation}
E_A(\boldsymbol s)=\frac14\sum_{\substack{i<j\\i,j\in A}}J^{(e)}_{ij}s_i s_j,
\end{equation}
with symmetric couplings $J^{(e)}_{ik}=J^{(e)}_{ki}$. Tracing the evolved state $\ket{\psi(t)}=e^{-itH_e}\bigotimes_{i=1}^N \ket{+_x}_i$ over the complement $A^c$ factorizes over all sites $k\notin A$, yielding the exact reduced density matrix
\begin{align}
[\rho_A(t)]_{\boldsymbol s,\boldsymbol s'}
&=2^{-|A|}e^{-it[E_A(\boldsymbol s)-E_A(\boldsymbol s')]}\nonumber\\
&\quad\times\prod_{k\notin A}\cos\!\left[\frac t4\sum_{i\in A}J^{(e)}_{ik}(s_i-s'_i)\right].
\label{eq:exact_reduced_moments}
\end{align}
For a two-body generator $H_S(\phi)=\sum_{i<j}g_{ij}H_i(\phi)H_j(\phi)$, evaluating $\braket{ H_S(\phi)}$ and $\braket{ H_S(\phi)^2}$ requires only expectation values $\mathrm{Tr}[\rho_A(t)O_A]$ with $|A|\le 4$, after reducing products with repeated site indices via the spin-$1/2$ algebra. In the numerical evaluation, we contract these moments directly with the distance-dependent couplings, grouping translated site configurations to avoid storing a four-index correlation tensor.

Since each single-site operator $H_i(\phi)=\sin\phi\,S_i^y+\cos\phi\,S_i^z$ is linear in $(\sin\phi,\cos\phi)$, the two-body generator $H_S(\phi)$ is a homogeneous degree-2 trigonometric polynomial in $(\sin\phi,\cos\phi)$, and the resulting QFI $\mathcal{I}_Q(t,\phi)=4\operatorname{Var}_{\psi(t)}H_S(\phi)$ expands strictly into even harmonics up to fourth order:
\begin{align}
\mathcal I_Q(t,\phi)
={}&c_0+c_2\cos2\phi+s_2\sin2\phi\nonumber\\
&+c_4\cos4\phi+s_4\sin4\phi,
\label{eq:exact_angular_harmonics}
\end{align}
with real time-dependent coefficients determined by the contracted moments. For the local probe $\sum_i H_i(\phi)$, only the zeroth and second harmonics appear. At each time $t$, we find all stationary points of Eq.~\eqref{eq:exact_angular_harmonics} in $[0,\pi)$ and select the global maximum, giving an exact optimization within the common-direction family up to floating-point precision. For $N\le 8$, direct comparison with full Hilbert-space evolution confirms the first and second moments as well as the QFI at both fixed and optimal angles, and the selected optima match a dense angular scan and the stationarity condition, with QFI deviations below $10^{-14}$. As an analytical check on both the moment contraction and the time convention in Eq.~\eqref{eq:numerical_preparation}, the two-spin local probe obeys 
\begin{equation}
\mathcal{I}_Q^{\mathrm{loc}}(t)=2+2|\sin(J^{(e)}_{12}t/2)|.
\label{eq:two_spin_time_check}
\end{equation}
In particular, the factor $4$ in Eq.~\eqref{eq:numerical_preparation} converts between Pauli and physical-spin couplings; it does not rescale the local preparation time relative to the two-body calculation.

For completeness, the finite-time peak-selection rule in Sec.~\ref{sec:numerics} is defined as follows. On the positive time grid $0<t_1<\dots<t_M$, let $r_j:=\mathcal{I}_Q(t_j)/t_j$. After at least one decreasing step ($r_{j+1}<r_j$), let $j_0$ be the smallest index such that $r_{j_0+k}>r_{j_0+k-1}$ for $k=1,2,3$, and set the regular window $\mathcal{W}_{\mathrm{reg}}=\{t_j:j_s\le j\le M\}$ with $j_s=j_0+1$. Then, we take $j^\ast=\operatorname*{arg\,max}_{j_s\le j\le M} r_j$ (choosing the earliest index in case of a tie), set $t^\ast=t_{j^\ast}$, and accept the peak only if $j^\ast<M$ and $r_{j^\ast}\ge 1.10\,r_{j_s}$. Curves without such a window or accepted interior peak are excluded from the size fit. For each accepted family, $\Delta_{\mathrm{opt}}$ is given by the slope of a linear fit of $\log r_{j^\ast}$ versus $\log N$, minus 1.

For $\alpha=0.5$, this criterion accepts 89 of the 91 local and two-body curves over the seven fitted sizes. The two rejected curves are the $\beta=0$ results at $N=40$ and $60$, whose rebounds are about $0.5\%$ and $6.2\%$. Shortening the time window from $4$ to $2$ leaves all accepted peaks and the fitted exponents unchanged. Evaluating $\mathcal{I}_Q(t)/t$ at the half-step offsets $t^\ast\pm 0.00625$ around each accepted peak yields relative increases below $6.4\times 10^{-5}$ over the primary-grid value $r_{j^\ast}$, confirming negligible sensitivity to the grid spacing. By contrast, finite-size shifts remain visible across the accessible range: restricting the bare $\beta=0.4$ fit to $N\ge 80$, for example, increases $\Delta_{\mathrm{opt}}$ from $1.084$ to $1.238$. The single-size $N=80$ diagnostic curves for $\alpha=1.5$, $2.5$, and $3.5$ in Figs.~\ref{fig:alpha_gt_1_advantage} and~\ref{fig:larger_alpha_extra} are evaluated on nonuniform grids over $t\in[0,4]$ containing $778$, $929$, and $1022$ positive time samples, respectively, and are not used for $\Delta_{\mathrm{opt}}$ fits.

\section{A waveguide-mediated interrogation example}
\label{app:giant_atoms}

In the main text, lifting the precision bound under the bare-probe convention relies on a two-body generator whose coupling weight grows superextensively at fixed microscopic coupling strength. In single-mode cavity architectures, increasing $N$ typically dilutes the per-qubit coupling via the mode volume, naturally enforcing an extensive normalization. Here we give a concrete waveguide-QED example in which a fixed local port coupling realizes a superextensive two-body interrogation operator without single-mode $1/N$ dilution, while illustrating how finite propagation delays and hardware constraints bound the usable system size.

We start from the weak-coupling, negligible-delay Markovian description of $N$ two-level giant atoms (qubits) coupled to an open, lossless, bidirectional one-dimensional waveguide~\cite{kockum2018}. Each qubit $i\in\{1,\dots,N\}$ couples to the waveguide at two connection points (ports) $x_{i,1}$ and $x_{i,2}$, each with bare radiative rate $\gamma$ (summed over both propagation directions), and all qubits share a calibrated common transition frequency $\omega_0$. In the frame rotating at $\omega_0$ ($\hbar=1$), the multi-atom dynamics is governed by the Lindblad master equation~\cite{kockum2018}
\begin{equation}
\dot{\rho}=-i[H_{\mathrm{eff}},\rho]+\sum_{i,j=1}^{N}\Gamma_{ij}\!\left(\sigma_i^-\rho\sigma_j^+-\frac{1}{2}\{\sigma_j^+\sigma_i^-,\rho\}\right),
\label{eq:giant_master}
\end{equation}
with effective coherent Hamiltonian
\begin{equation}
H_{\mathrm{eff}}=\sum_{i=1}^{N}\delta\omega_i^{\mathrm{int}}\sigma_i^+\sigma_i^-+\sum_{i<j}g_{ij}\bigl(\sigma_i^+\sigma_j^-+\sigma_i^-\sigma_j^+\bigr),
\label{eq:giant_Heff}
\end{equation}
where $\sigma_i^\pm=(\sigma_i^x\pm i\sigma_i^y)/2$ and $\sigma_i^{x,y,z}$ are Pauli operators. Denoting the propagation phase between port $n$ of qubit $i$ and port $m$ of qubit $j$ by $\phi_{i_n,j_m}:=\omega_0|x_{i,n}-x_{j,m}|/v$ (where $v$ is the waveguide propagation velocity near $\omega_0$), the interference frequency shifts, decay rates, and exchange couplings are given by~\cite{kockum2018}
\begin{align}
\delta\omega_i^{\mathrm{int}}&=\gamma\sin\phi_{i_1,i_2}, \qquad \Gamma_{ij}=\gamma\sum_{n,m=1}^{2}\cos\phi_{i_n,j_m}, \nonumber\\
g_{ij}&=\frac{\gamma}{2}\sum_{n,m=1}^{2}\sin\phi_{i_n,j_m} \quad (i\ne j),
\label{eq:giant_coeffs}
\end{align}
where $\Gamma_{ii}=2\gamma(1+\cos\phi_{i_1,i_2})$ is the individual radiative decay rate of qubit $i$.

\begin{figure}[t]
  \centering
  \includegraphics[width=\columnwidth]{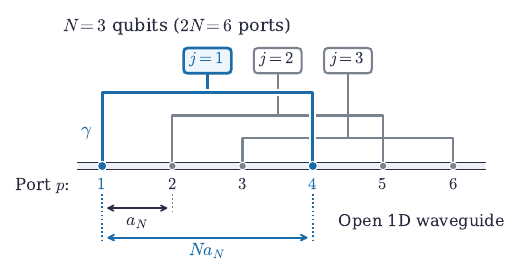}
  \caption{Fully braided port geometry for $N=3$ giant-atom qubits ($2N=6$ ports) along an open bidirectional waveguide. The port pairs are $(1,4)$, $(2,5)$, and $(3,6)$ for qubits $j=1,2,3$, respectively, with common single-port radiative rate $\gamma$. The arrows mark the adjacent-port spacing $a_N$ and the intra-qubit port separation $Na_N$ for qubit $j=1$ (blue).}
  \label{fig:giant_atom_ports}
\end{figure}

We now specialize to a fully braided geometry on $2N$ equally spaced ports along the open waveguide, located at $x_p=p a_N$ ($p=1,\dots,2N$), where $a_N$ is the uniform spacing between adjacent ports. Each qubit $j\in\{1,\dots,N\}$ attaches at ports $j$ and $j+N$,
\begin{equation}
x_{j,1}=j a_N, \qquad x_{j,2}=(j+N)a_N,
\end{equation}
so that the ports of any pair $i<j$ alternate in the order $(i,j,i+N,j+N)$, as illustrated for $N=3$ in Fig.~\ref{fig:giant_atom_ports}. We choose the adjacent-port propagation phase to be
\begin{equation}
\phi_N:=\frac{\omega_0 a_N}{v}=2\pi m+\frac{\pi}{N}, \qquad m\ge 1,
\label{eq:giant_geometry}
\end{equation}
with a fixed positive integer $m$ so that $a_N$ remains finite as $N$ grows.

Each qubit's two ports are separated by $\phi_{i_1,i_2}=N\phi_N=(2mN+1)\pi$, so both $\Gamma_{ii}=0$ and $\delta\omega_i^{\mathrm{int}}=0$. For any pair $(i,j)$ with index separation $d=|i-j|\in\{1,\dots,N-1\}$, the four inter-qubit port distances $|x_{i,n}-x_{j,m}|/a_N$ are $d$, $d$, $N-d$, and $N+d$. Because $N\phi_N=(2mN+1)\pi$ implies $\cos[(N\pm d)\phi_N]=-\cos(d\phi_N)$ and $\sin[(N-d)\phi_N]+\sin[(N+d)\phi_N]=0$, Eq.~\eqref{eq:giant_coeffs} yields $\Gamma_{ij}=0$ for all $i,j$ and
\begin{equation}
g_{ij}=\gamma\sin(d\phi_N)=\gamma a_{ij}, \qquad a_{ij}:=\sin\!\left(\frac{\pi|i-j|}{N}\right).
\label{eq:giant_exchange}
\end{equation}
All individual and collective radiative decay rates and interference shifts thus vanish identically across the entire $2^N$-dimensional Hilbert space, reducing Eq.~\eqref{eq:giant_master} to purely unitary evolution under the coherent exchange Hamiltonian
\begin{align}
H_{\mathrm{ex}}&=\gamma A_N=\sum_{i<j}g_{ij}B_{ij}, \nonumber\\
B_{ij}&:=\sigma_i^+\sigma_j^-+\sigma_i^-\sigma_j^+=\frac{1}{2}(\sigma_i^x\sigma_j^x+\sigma_i^y\sigma_j^y).
\label{eq:giant_hamiltonian}
\end{align}

To estimate the local port rate $\gamma$ (as demonstrated for two qubits in Ref.~\cite{kannan2020}), we assume that each qubit is spectroscopically calibrated to the decoherence-free frequency $\omega_0$ (including single-port Lamb shifts) with relative port strengths fixed; because the decoherence-free condition $\cos[N\omega_0 a_N/v]=-1$ depends only on the waveguide dispersion and port spacing, this calibration fixes the dressed frequency $\omega_0$ and geometric phases $\phi_N$ independently of $\gamma$. Encoding for a fixed duration $\tau$ then implements $U_\gamma=e^{-i\gamma H_S}$ with two-body interrogation generator
\begin{equation}
H_S=G_\gamma=\tau A_N=\frac{\tau}{2}\sum_{i<j}a_{ij}\bigl(\sigma_i^x\sigma_j^x+\sigma_i^y\sigma_j^y\bigr).
\label{eq:giant_generator}
\end{equation}
This is a sum of two unit-norm two-body channels of the form~\eqref{eq:two_body_general}, each with coefficient $\tau a_{ij}/2$ and combined pair weight $\tau a_{ij}$. Because $\sin[\pi(N-k)/N]=\sin(\pi k/N)$, mapping the left separations $1,\dots,i-1$ of any fixed site $i$ to $N-i+1,\dots,N-1$ shows that every site sees the same set of couplings $\{a_{ij}\}_{j\ne i}=\{\sin(\pi d/N)\}_{d=1}^{N-1}$. The coupling weights of Sec.~\ref{sec:nlinterrodyna} are therefore strictly uniform:
\begin{align}
r_N&:=\sum_{d=1}^{N-1}\sin\!\left(\frac{\pi d}{N}\right)=\cot\!\left(\frac{\pi}{2N}\right)\sim\frac{2}{\pi}N, \nonumber\\
w_i&=w=\tau r_N\sim\frac{2\tau}{\pi}N, \nonumber\\
W&=\frac{1}{2}Nw=\frac{1}{2}\tau N r_N\sim\frac{\tau}{\pi}N^2.
\label{eq:giant_weights}
\end{align}
Since $\|B_{ij}\|=1$, we have $\|H_S\|_s\le 2W$; conversely, $\ket{+x}^{\otimes N}$ has expectation $W/2$ whereas the unexcited (bare all-down) state $\ket{\downarrow}^{\otimes N}$ has eigenvalue zero, so $\lambda_{\max}(H_S)\ge W/2$ and $\lambda_{\min}(H_S)\le 0$; thus $W/2\le\|H_S\|_s\le 2W$ and $\|H_S\|_s=\Theta(W)=\Theta(\tau N^2)$. Applying the endpoint-kernel sum~\eqref{eq:endpoint_weight_sum} across both channels accounts for all $XX$--$YY$ cross terms with combined pair weight $\tau a_{ij}$, preserving Eq.~\eqref{eq:weighted_probe_bound} with the same constants. Because Eq.~\eqref{eq:endpoint_weight_sum} depends on the interrogation couplings only through the per-site weights $w_i$ and not on how the qubit labels are embedded in the preparation lattice, the bound applies to any resource state prepared beforehand (with waveguide coupling switched off) under $D$-dimensional power-law dynamics of exponent $\alpha$---for instance, a 1D chain along a straight waveguide ($D=1$) or a 2D qubit array routed through a meandering 1D waveguide ($D=2$). Using $w=2W/N$, Eq.~\eqref{eq:weighted_spectral_interpretation} then yields, for $\alpha>2D$,
\begin{equation}
\mathcal{I}_\gamma(t)=\mathcal{I}_Q[\rho(t),H_S]\lesssim \tau^2 N^4\min\!\left\{1,\frac{R_L(t)^D}{N}\right\},
\label{eq:giant_qfi_bound}
\end{equation}
with the spectral-width bound $\mathcal{I}_\gamma^{\max}\le\|H_S\|_s^2=\Theta(\tau^2 N^4)$ for all $\alpha$. At fixed $\tau=O(1)$, this corresponds to $u=4$ in Eq.~\eqref{eq:unified_qfi_bounds} and places the generator in the same leading-exponent sector as the global-range bare probes ($\eta=0$ and $\beta=1/D$) in Sec.~\ref{sec:bounds}. If the parameter of interest is instead the per-site exchange rate $\lambda=\gamma r_N$, then $H_{\mathrm{ex}}(\lambda)=\lambda A_N/r_N$, giving $G_\lambda=G_\gamma/r_N$ and $\mathcal{I}_\lambda(t)=\mathcal{I}_\gamma(t)/r_N^2$ for the same prepared state. Since $r_N=\Theta(N)$, the corresponding exponent decreases from $u=4$ to $\tilde{u}=2$, restoring the local-probe bound on the leading exponent. Reducing the operating value of $\gamma$ alone leaves $G_\gamma=\tau A_N$ unchanged in this model.

Although a uniform one-dimensional waveguide continuum avoids single-mode $1/N$ dilution of $\gamma$, scaling up the array increases the physical array length and maximum propagation delay $T_{\mathrm{prop}}=(2N-1)a_N/v$. Under the Markovian exchange Hamiltonian~\eqref{eq:giant_hamiltonian}, the rotating-frame derivative of each local coupling operator obeys $\|\dot{\sigma}_i^-\|=\|[H_{\mathrm{ex}},\sigma_i^-]\|=\|\sum_{j\ne i}g_{ij}\sigma_i^z\sigma_j^-\|\le\sum_{j\ne i}g_{ij}=\gamma r_N$. Over one end-to-end propagation time $T_{\mathrm{prop}}$, the norm change of $\sigma_i^-$ is therefore bounded by the dimensionless retardation parameter
\begin{align}
\epsilon_{\mathrm{del}}&:=\gamma r_N T_{\mathrm{prop}}\sim 8m\frac{\gamma}{\omega_0}N^2.
\label{eq:giant_delay_scale}
\end{align}

Neglecting retardation in the Markovian master equation~\cite{kockum2018} requires the local self-consistency condition $\epsilon_{\mathrm{del}}\ll 1$, which restricts the array size to $N\ll[\omega_0/(8m\gamma)]^{1/2}$ at large $N$. For the two-qubit braided device of Ref.~\cite{kannan2020}, where $\omega_0/2\pi=4.645\,\mathrm{GHz}$ and the measured exchange coupling $g_{12}/2\pi=2\,\mathrm{MHz}$ sets $\gamma/2\pi=2\,\mathrm{MHz}$ via Eq.~\eqref{eq:giant_exchange}, taking $m=1$ in Eq.~\eqref{eq:giant_delay_scale} gives $\epsilon_{\mathrm{del}}\simeq 0.082$, $0.341$, and $1.37$ at $N=5$, $10$, and $20$, respectively; quantifying the resulting error in the accumulated QFI would additionally depend on the encoding state and duration $\tau$. Because the Markovian boundary scales as $(\omega_0/\gamma)^{1/2}$, smaller coupling-to-frequency ratios $\gamma/\omega_0$, obtained via weaker port couplings paired with longer intrinsic coherence times or via higher operating frequencies, can extend this window to substantially larger arrays. For example, $\gamma/\omega_0=10^{-5}$ at $m=1$ raises $[\omega_0/(8\gamma)]^{1/2}$ above $10^2$ and reduces $\epsilon_{\mathrm{del}}$ to $0.032$ at $N=20$ and $0.20$ at $N=50$. A superconducting implementation further requires that the collective exchange scale $\gamma r_N$ remain small compared with the transmon anharmonicity, and that waveguide propagation loss, phase errors, and intrinsic decoherence remain small over $\tau$. It also requires separately controlled, $\gamma$-independent state preparation, with waveguide-mediated exchange and emission suppressed during this stage. Consequently, the $\Theta(\tau N^2)$ generator scaling characterizes a finite-$N$ Markovian effective window rather than an unrestricted fixed-device thermodynamic limit.

\bibliography{ref}

@article{chu2023,
  title = {Strong Quantum Metrological Limit from Many-Body Physics},
  author = {Chu, Yaoming and Li, Xiangbei and Cai, Jianming},
  journal = {Phys. Rev. Lett.},
  volume = {130},
  issue = {17},
  pages = {170801},
  numpages = {7},
  year = {2023},
  month = {Apr},
  publisher = {American Physical Society},
  doi = {10.1103/PhysRevLett.130.170801},
  url = {https://link.aps.org/doi/10.1103/PhysRevLett.130.170801}
}

@article{shi2024,
  title = {Universal Shot-Noise Limit for Quantum Metrology with Local {Hamiltonians}},
  author = {Shi, Hai-Long and Guan, Xi-Wen and Yang, Jing},
  journal = {Phys. Rev. Lett.},
  volume = {132},
  issue = {10},
  pages = {100803},
  numpages = {7},
  year = {2024},
  month = {Mar},
  publisher = {American Physical Society},
  doi = {10.1103/PhysRevLett.132.100803},
  url = {https://link.aps.org/doi/10.1103/PhysRevLett.132.100803}
}

@article{giovannetti2011, title={Advances in quantum metrology}, volume={5}, ISSN={1749-4893}, url={http://dx.doi.org/10.1038/nphoton.2011.35}, DOI={10.1038/nphoton.2011.35}, number={4}, journal={Nat. Photonics}, publisher={Springer Science and Business Media LLC}, author={Giovannetti, Vittorio and Lloyd, Seth and Maccone, Lorenzo}, year={2011}, month=mar, pages={222--229} }

@article{toth2014,
doi = {10.1088/1751-8113/47/42/424006},
url = {https://doi.org/10.1088/1751-8113/47/42/424006},
year = {2014},
month = {oct},
publisher = {IOP Publishing},
volume = {47},
number = {42},
pages = {424006},
author = {Tóth, Géza and Apellaniz, Iagoba},
title = {Quantum metrology from a quantum information science perspective},
journal = {J. Phys. A: Math. Theor.}
}

@article{pezze2018,
  title = {Quantum metrology with nonclassical states of atomic ensembles},
  author = {Pezz\`e, Luca and Smerzi, Augusto and Oberthaler, Markus K. and Schmied, Roman and Treutlein, Philipp},
  journal = {Rev. Mod. Phys.},
  volume = {90},
  issue = {3},
  pages = {035005},
  numpages = {70},
  year = {2018},
  month = {Sep},
  publisher = {American Physical Society},
  doi = {10.1103/RevModPhys.90.035005},
  url = {https://link.aps.org/doi/10.1103/RevModPhys.90.035005}
}

@article{huang2024,
	author = {Huang, Jiahao and Zhuang, Min and Lee, Chaohong},
	doi = {10.1063/5.0204102},
	issn = {1931-9401},
	journal = {Appl. Phys. Rev.},
	month = {07},
	number = {3},
	pages = {031302},
	title = {Entanglement-enhanced quantum metrology: From standard quantum limit to {{Heisenberg}} limit},
	url = {https://doi.org/10.1063/5.0204102},
	volume = {11},
	year = {2024},
}

@ARTICLE{dowling2015,
  author={Dowling, Jonathan P. and Seshadreesan, Kaushik P.},
  journal={J. Lightwave Technol.}, 
  title={Quantum Optical Technologies for Metrology, Sensing, and Imaging}, 
  year={2015},
  volume={33},
  number={12},
  pages={2359-2370},
  doi={10.1109/JLT.2014.2386795}}

@article{helstrom1969, title={Quantum detection and estimation theory}, volume={1}, ISSN={1572-9613}, url={http://dx.doi.org/10.1007/bf01007479}, DOI={10.1007/bf01007479}, number={2}, journal={J. Stat. Phys.}, publisher={Springer Science and Business Media LLC}, author={Helstrom, Carl W.}, year={1969}, pages={231--252} }

@article{paris2009,
	author = {Paris, Matteo G. A.},
	doi = {10.1142/S0219749909004839},
	journal = {Int. J. Quantum Inf.},
	number = {supp01},
	pages = {125-137},
	title = {Quantum estimation for quantum technology},
	url = {https://doi.org/10.1142/S0219749909004839},
	volume = {7},
	year = {2009}}

@article{braunstein1994,
  title = {Statistical distance and the geometry of quantum states},
  author = {Braunstein, Samuel L. and Caves, Carlton M.},
  journal = {Phys. Rev. Lett.},
  volume = {72},
  issue = {22},
  pages = {3439--3443},
  numpages = {0},
  year = {1994},
  month = {May},
  publisher = {American Physical Society},
  doi = {10.1103/PhysRevLett.72.3439},
  url = {https://link.aps.org/doi/10.1103/PhysRevLett.72.3439}
}

@incollection{greenberger1989,
	address = {Dordrecht},
	author = {Greenberger, Daniel M. and Horne, Michael A. and Zeilinger, Anton},
	booktitle = {Bell's Theorem, Quantum Theory and Conceptions of the Universe},
	doi = {10.1007/978-94-017-0849-4_10},
	editor = {Kafatos, Menas},
	isbn = {978-94-017-0849-4},
	pages = {69--72},
	publisher = {Springer Netherlands},
	title = {Going Beyond {Bell}'s Theorem},
	url = {https://doi.org/10.1007/978-94-017-0849-4_10},
	year = {1989},
}

@article{boixo2007,
  title = {Generalized Limits for Single-Parameter Quantum Estimation},
  author = {Boixo, Sergio and Flammia, Steven T. and Caves, Carlton M. and Geremia, JM},
  journal = {Phys. Rev. Lett.},
  volume = {98},
  issue = {9},
  pages = {090401},
  numpages = {4},
  year = {2007},
  month = {Feb},
  publisher = {American Physical Society},
  doi = {10.1103/PhysRevLett.98.090401},
  url = {https://link.aps.org/doi/10.1103/PhysRevLett.98.090401}
}

@article{giovannetti2004,
author = {Vittorio Giovannetti  and Seth Lloyd  and Lorenzo Maccone },
title = {Quantum-Enhanced Measurements: Beating the Standard Quantum Limit},
journal = {Science},
volume = {306},
number = {5700},
pages = {1330-1336},
year = {2004},
doi = {10.1126/science.1104149},
URL = {https://www.science.org/doi/abs/10.1126/science.1104149}
}

@article{rossi2020,
  title = {Noisy Quantum Metrology Enhanced by Continuous Nondemolition Measurement},
  author = {Rossi, Matteo A. C. and Albarelli, Francesco and Tamascelli, Dario and Genoni, Marco G.},
  journal = {Phys. Rev. Lett.},
  volume = {125},
  issue = {20},
  pages = {200505},
  numpages = {8},
  year = {2020},
  month = {Nov},
  publisher = {American Physical Society},
  doi = {10.1103/PhysRevLett.125.200505},
  url = {https://link.aps.org/doi/10.1103/PhysRevLett.125.200505}
}

@article{dooley2016,
  title = {Quantum metrology including state preparation and readout times},
  author = {Dooley, Shane and Munro, William J. and Nemoto, Kae},
  journal = {Phys. Rev. A},
  volume = {94},
  issue = {5},
  pages = {052320},
  numpages = {7},
  year = {2016},
  month = {Nov},
  publisher = {American Physical Society},
  doi = {10.1103/PhysRevA.94.052320},
  url = {https://link.aps.org/doi/10.1103/PhysRevA.94.052320}
}

@article{hayes2018,
	author = {Hayes, Anthony J and Dooley, Shane and Munro, William J and Nemoto, Kae and Dunningham, Jacob},
	doi = {10.1088/2058-9565/aac30b},
	journal = {Quantum Sci. Technol.},
	month = {may},
	number = {3},
	pages = {035007},
	publisher = {IOP Publishing},
	title = {Making the most of time in quantum metrology: concurrent state preparation and sensing},
	url = {https://doi.org/10.1088/2058-9565/aac30b},
	volume = {3},
	year = {2018},
}

@article{puig2025,
  title = {From Dynamical to Steady-State Many-Body Metrology: Precision Limits and Their Attainability with Two-Body Interactions},
  author = {Puig, Ricard and Sekatski, Pavel and Erdman, Paolo Andrea and Abiuso, Paolo and Calsamiglia, John and Perarnau-Llobet, Mart\'{\i}},
  journal = {PRX Quantum},
  volume = {6},
  issue = {3},
  pages = {030309},
  numpages = {35},
  year = {2025},
  month = {Jul},
  publisher = {American Physical Society},
  doi = {10.1103/PRXQuantum.6.030309},
  url = {https://link.aps.org/doi/10.1103/PRXQuantum.6.030309}
}

@article{sarkar2025,
  title = {Exponentially-Enhanced Quantum Sensing with Many-Body Phase Transitions},
  author = {Sarkar, Saubhik and Bayat, Abolfazl and Bose, Sougato and Ghosh, Roopayan},
  year = 2025,
  month = jun,
  journal = {Nat. Commun.},
  volume = {16},
  number = {1},
  pages = {5159},
  issn = {2041-1723},
  doi = {10.1038/s41467-025-60291-6},
}

@misc{hradil2026,
      title={Fundamental and operational limitations of {Fisher}-information-based quantum metrology},
      author={Zdeněk Hradil and Jaroslav Řeháček},
      year={2026},
      eprint={2603.08306},
      archivePrefix={arXiv},
      primaryClass={quant-ph},
      url={https://arxiv.org/abs/2603.08306}, 
}

@misc{hastings2010,
      title={Locality in Quantum Systems}, 
      author={M. B. Hastings},
      year={2010},
      eprint={1008.5137},
      archivePrefix={arXiv},
      primaryClass={math-ph},
      url={https://arxiv.org/abs/1008.5137}, 
}

@article{bravyi2006,
  title = {{{Lieb-Robinson}} Bounds and the Generation of Correlations and Topological Quantum Order},
  author = {Bravyi, S. and Hastings, M. B. and Verstraete, F.},
  journal = {Phys. Rev. Lett.},
  volume = {97},
  issue = {5},
  pages = {050401},
  numpages = {4},
  year = {2006},
  month = {Jul},
  publisher = {American Physical Society},
  doi = {10.1103/PhysRevLett.97.050401},
  url = {https://link.aps.org/doi/10.1103/PhysRevLett.97.050401}
}

@article{napolitano2011, title={Interaction-based quantum metrology showing scaling beyond the {{Heisenberg}} limit}, volume={471}, ISSN={1476-4687}, url={http://dx.doi.org/10.1038/nature09778}, DOI={10.1038/nature09778}, number={7339}, journal={Nature}, publisher={Springer Science and Business Media LLC}, author={Napolitano, M. and Koschorreck, M. and Dubost, B. and Behbood, N. and Sewell, R. J. and Mitchell, M. W.}, year={2011}, month=mar, pages={486--489} }

@article{rams2018,
  title = {At the Limits of Criticality-Based Quantum Metrology: Apparent Super-{Heisenberg} Scaling Revisited},
  author = {Rams, Marek M. and Sierant, Piotr and Dutta, Omyoti and Horodecki, Pawe{\l{}} and Zakrzewski, Jakub},
  journal = {Phys. Rev. X},
  volume = {8},
  issue = {2},
  pages = {021022},
  numpages = {16},
  year = {2018},
  month = {Apr},
  publisher = {American Physical Society},
  doi = {10.1103/PhysRevX.8.021022},
  url = {https://link.aps.org/doi/10.1103/PhysRevX.8.021022}
}

@article{luis2004,
	author = {Alfredo Luis},
	doi = {10.1016/j.physleta.2004.06.080},
	issn = {0375-9601},
	journal = {Phys. Lett. A},
	number = {1},
	pages = {8-13},
	title = {Nonlinear transformations and the {{Heisenberg}} limit},
	url = {https://www.sciencedirect.com/science/article/pii/S0375960104009090},
	volume = {329},
	year = {2004},
}

@article{gross2010, title={Nonlinear atom interferometer surpasses classical precision limit}, volume={464}, ISSN={1476-4687}, url={http://dx.doi.org/10.1038/nature08919}, DOI={10.1038/nature08919}, number={7292}, journal={Nature}, publisher={Springer Science and Business Media LLC}, author={Gross, C. and Zibold, T. and Nicklas, E. and Estève, J. and Oberthaler, M. K.}, year={2010}, month=mar, pages={1165--1169} }

@article{beau2017,
  title = {Nonlinear Quantum Metrology of Many-Body Open Systems},
  author = {Beau, M. and del Campo, A.},
  journal = {Phys. Rev. Lett.},
  volume = {119},
  issue = {1},
  pages = {010403},
  numpages = {6},
  year = {2017},
  month = {Jul},
  publisher = {American Physical Society},
  doi = {10.1103/PhysRevLett.119.010403},
  url = {https://link.aps.org/doi/10.1103/PhysRevLett.119.010403}
}

@article{albarelli2018,
  doi = {10.22331/q-2018-12-03-110},
  url = {https://doi.org/10.22331/q-2018-12-03-110},
  title = {Restoring {H}eisenberg scaling in noisy quantum metrology by monitoring the environment},
  author = {Albarelli, Francesco and Rossi, Matteo A. C. and Tamascelli, Dario and Genoni, Marco G.},
  journal = {{Quantum}},
  issn = {2521-327X},
  publisher = {{Verein zur F{\"{o}}rderung des Open Access Publizierens in den Quantenwissenschaften}},
  volume = {2},
  pages = {110},
  month = dec,
  year = {2018}
}

@article{moses2017,
  title = {New Frontiers for Quantum Gases of Polar Molecules},
  author = {Moses, Steven~A. and Covey, Jacob~P. and Miecnikowski, Matthew~T. and Jin, Deborah~S. and Ye, Jun},
  year = 2017,
  month = jan,
  journal = {Nat. Phys.},
  volume = {13},
  number = {1},
  pages = {13--20},
  issn = {1745-2481},
  doi = {10.1038/nphys3985}
}

@article{marciniak2022,
  title = {Optimal Metrology with Programmable Quantum Sensors},
  author = {Marciniak, Christian D. and Feldker, Thomas and Pogorelov, Ivan and Kaubruegger, Raphael and Vasilyev, Denis V. and {van Bijnen}, Rick and Schindler, Philipp and Zoller, Peter and Blatt, Rainer and Monz, Thomas},
  year = 2022,
  month = mar,
  journal = {Nature},
  volume = {603},
  number = {7902},
  pages = {604--609},
  issn = {1476-4687},
  doi = {10.1038/s41586-022-04435-4}}

@article{bornet2023,
  title = {Scalable Spin Squeezing in a Dipolar {{Rydberg}} Atom Array},
  author = {Bornet, Guillaume and Emperauger, Gabriel and Chen, Cheng and Ye, Bingtian and Block, Maxwell and Bintz, Marcus and Boyd, Jamie A. and Barredo, Daniel and Comparin, Tommaso and Mezzacapo, Fabio and Roscilde, Tommaso and Lahaye, Thierry and Yao, Norman Y. and Browaeys, Antoine},
  year = 2023,
  month = sep,
  journal = {Nature},
  volume = {621},
  number = {7980},
  pages = {728--733},
  issn = {1476-4687},
  doi = {10.1038/s41586-023-06414-9}
}

@article{eckner2023,
  title = {Realizing Spin Squeezing with {{Rydberg}} Interactions in an Optical Clock},
  author = {Eckner, William J. and Darkwah Oppong, Nelson and Cao, Alec and Young, Aaron W. and Milner, William R. and Robinson, John M. and Ye, Jun and Kaufman, Adam M.},
  year = 2023,
  month = sep,
  journal = {Nature},
  volume = {621},
  number = {7980},
  pages = {734--739},
  issn = {1476-4687},
  doi = {10.1038/s41586-023-06360-6}
}

@article{saffman2010,
  title = {Quantum information with {{Rydberg}} atoms},
  author = {Saffman, M. and Walker, T. G. and M\o{}lmer, K.},
  journal = {Rev. Mod. Phys.},
  volume = {82},
  issue = {3},
  pages = {2313--2363},
  numpages = {0},
  year = {2010},
  month = {Aug},
  publisher = {American Physical Society},
  doi = {10.1103/RevModPhys.82.2313},
  url = {https://link.aps.org/doi/10.1103/RevModPhys.82.2313}
}

@article{blatt2012,
  title = {Quantum Simulations with Trapped Ions},
  author = {Blatt, R. and Roos, C. F.},
  year = 2012,
  month = apr,
  journal = {Nat. Phys.},
  volume = {8},
  number = {4},
  pages = {277--284},
  issn = {1745-2481},
  doi = {10.1038/nphys2252}
}

@article{monroe2013,
author = {C. Monroe  and J. Kim },
title = {Scaling the Ion Trap Quantum Processor},
journal = {Science},
volume = {339},
number = {6124},
pages = {1164-1169},
year = {2013},
doi = {10.1126/science.1231298},
URL = {https://www.science.org/doi/abs/10.1126/science.1231298}}

@article{britton2012,
  title = {Engineered Two-Dimensional {{Ising}} Interactions in a Trapped-Ion Quantum Simulator with Hundreds of Spins},
  author = {Britton, Joseph W. and Sawyer, Brian C. and Keith, Adam C. and Wang, C.-C. Joseph and Freericks, James K. and Uys, Hermann and Biercuk, Michael J. and Bollinger, John J.},
  year = 2012,
  month = apr,
  journal = {Nature},
  volume = {484},
  number = {7395},
  pages = {489--492},
  issn = {1476-4687},
  doi = {10.1038/nature10981}
}

@article{zhang2017,
  title = {Observation of a Many-Body Dynamical Phase Transition with a 53-Qubit Quantum Simulator},
  author = {Zhang, J. and Pagano, G. and Hess, P. W. and Kyprianidis, A. and Becker, P. and Kaplan, H. and Gorshkov, A. V. and Gong, Z.-X. and Monroe, C.},
  year = 2017,
  month = nov,
  journal = {Nature},
  volume = {551},
  number = {7682},
  pages = {601--604},
  issn = {1476-4687},
  doi = {10.1038/nature24654}
}

@article{bernien2017,
  title = {Probing Many-Body Dynamics on a 51-Atom Quantum Simulator},
  author = {Bernien, Hannes and Schwartz, Sylvain and Keesling, Alexander and Levine, Harry and Omran, Ahmed and Pichler, Hannes and Choi, Soonwon and Zibrov, Alexander S. and Endres, Manuel and Greiner, Markus and Vuleti{\'c}, Vladan and Lukin, Mikhail D.},
  year = 2017,
  month = nov,
  journal = {Nature},
  volume = {551},
  number = {7682},
  pages = {579--584},
  issn = {1476-4687},
  doi = {10.1038/nature24622}
}

@article{browaeys2020,
  title = {Many-Body Physics with Individually Controlled {{Rydberg}} Atoms},
  author = {Browaeys, Antoine and Lahaye, Thierry},
  year = 2020,
  month = feb,
  journal = {Nat. Phys.},
  volume = {16},
  number = {2},
  pages = {132--142},
  issn = {1745-2481},
  doi = {10.1038/s41567-019-0733-z}
}

@article{guardado2018,
  title = {Probing the Quench Dynamics of Antiferromagnetic Correlations in a {2D} Quantum {Ising} Spin System},
  author = {Guardado-Sanchez, Elmer and Brown, Peter T. and Mitra, Debayan and Devakul, Trithep and Huse, David A. and Schau\ss{}, Peter and Bakr, Waseem S.},
  journal = {Phys. Rev. X},
  volume = {8},
  issue = {2},
  pages = {021069},
  numpages = {8},
  year = {2018},
  month = {Jun},
  publisher = {American Physical Society},
  doi = {10.1103/PhysRevX.8.021069},
  url = {https://link.aps.org/doi/10.1103/PhysRevX.8.021069}
}

@article{scholl2021,
  title = {Quantum Simulation of {{2D}} Antiferromagnets with Hundreds of {{Rydberg}} Atoms},
  author = {Scholl, Pascal and Schuler, Michael and Williams, Hannah J. and Eberharter, Alexander A. and Barredo, Daniel and Schymik, Kai-Niklas and Lienhard, Vincent and Henry, Louis-Paul and Lang, Thomas C. and Lahaye, Thierry and L{\"a}uchli, Andreas M. and Browaeys, Antoine},
  year = 2021,
  month = jul,
  journal = {Nature},
  volume = {595},
  number = {7866},
  pages = {233--238},
  issn = {1476-4687},
  doi = {10.1038/s41586-021-03585-1}
}

@misc{choi2017,
      title={Quantum metrology based on strongly correlated matter},
      author={Soonwon Choi and Norman Y. Yao and Mikhail D. Lukin},
      year={2017},
      eprint={1801.00042},
      archivePrefix={arXiv},
      primaryClass={quant-ph},
      url={https://arxiv.org/abs/1801.00042}, 
}

@article{zheng2022,
  title = {Preparation of Metrological States in Dipolar-Interacting Spin Systems},
  author = {Zheng, Tian-Xing and Li, Anran and Rosen, Jude and Zhou, Sisi and Koppenh{\"o}fer, Martin and Ma, Ziqi and Chong, Frederic T. and Clerk, Aashish A. and Jiang, Liang and Maurer, Peter C.},
  year = 2022,
  month = dec,
  journal = {npj Quantum Inf.},
  volume = {8},
  number = {1},
  pages = {150},
  issn = {2056-6387},
  doi = {10.1038/s41534-022-00667-4}
}

@article{giovannetti2006,
  title = {Quantum Metrology},
  author = {Giovannetti, Vittorio and Lloyd, Seth and Maccone, Lorenzo},
  journal = {Phys. Rev. Lett.},
  volume = {96},
  issue = {1},
  pages = {010401},
  numpages = {4},
  year = {2006},
  month = {Jan},
  publisher = {American Physical Society},
  doi = {10.1103/PhysRevLett.96.010401},
  url = {https://link.aps.org/doi/10.1103/PhysRevLett.96.010401}
}

@article{luo2003,
  title = {{{Wigner-Yanase}} Skew Information and Uncertainty Relations},
  author = {Luo, Shunlong},
  journal = {Phys. Rev. Lett.},
  volume = {91},
  issue = {18},
  pages = {180403},
  numpages = {4},
  year = {2003},
  month = {Oct},
  publisher = {American Physical Society},
  doi = {10.1103/PhysRevLett.91.180403},
  url = {https://link.aps.org/doi/10.1103/PhysRevLett.91.180403}
}

@article{luo2004,
  author = {Luo, Shunlong},
  title = {Wigner-{Yanase} skew information vs. quantum {Fisher} information},
  journal = {Proc. Am. Math. Soc.},
  volume = {132},
  number = {3},
  pages = {885--890},
  year = {2004},
  doi = {10.1090/S0002-9939-03-07175-2},
  url = {https://doi.org/10.1090/S0002-9939-03-07175-2}
}

@article{gibilisco2009,
 ISSN = {00029939, 10886826},
 URL = {http://www.jstor.org/stable/20535739},
 author = {Paolo Gibilisco and Daniele Imparato and Tommaso Isola},
 journal = {Proc. Am. Math. Soc.},
 number = {1},
 pages = {317--327},
 publisher = {American Mathematical Society},
 title = {Inequalities for Quantum {{Fisher}} Information},
 volume = {137},
 year = {2009}
}

@article{kac1963,
  title = {On the van der {Waals} theory of the vapor-liquid equilibrium. {I}. {Discussion} of a one-dimensional model},
  author = {Kac, M. and Uhlenbeck, G. E. and Hemmer, P. C.},
  year = 1963,
  month = feb,
  journal = {J. Math. Phys.},
  volume = {4},
  number = {2},
  pages = {216--228},
  issn = {0022-2488},
  doi = {10.1063/1.1703946}
}

@article{defenu2023,
  title = {Long-range interacting quantum systems},
  author = {Defenu, Nicol\`o and Donner, Tobias and Macr\`{\i}, Tommaso and Pagano, Guido and Ruffo, Stefano and Trombettoni, Andrea},
  journal = {Rev. Mod. Phys.},
  volume = {95},
  issue = {3},
  pages = {035002},
  numpages = {70},
  year = {2023},
  month = {Aug},
  publisher = {American Physical Society},
  doi = {10.1103/RevModPhys.95.035002},
  url = {https://link.aps.org/doi/10.1103/RevModPhys.95.035002}
}

@article{hastings2004,
  title = {Locality in Quantum and {Markov} Dynamics on Lattices and Networks},
  author = {Hastings, M. B.},
  journal = {Phys. Rev. Lett.},
  volume = {93},
  issue = {14},
  pages = {140402},
  numpages = {4},
  year = {2004},
  month = {Sep},
  publisher = {American Physical Society},
  doi = {10.1103/PhysRevLett.93.140402},
  url = {https://link.aps.org/doi/10.1103/PhysRevLett.93.140402}
}

@article{hastings2006,
  title = {Spectral gap and exponential decay of correlations},
  author = {Hastings, Matthew B. and Koma, Tohru},
  year = 2006,
  month = aug,
  journal = {Commun. Math. Phys.},
  volume = {265},
  number = {3},
  pages = {781--804},
  issn = {1432-0916},
  doi = {10.1007/s00220-006-0030-4}
}

@article{tran2019,
  title = {Locality and Digital Quantum Simulation of Power-Law Interactions},
  author = {Tran, Minh C. and Guo, Andrew Y. and Su, Yuan and Garrison, James R. and Eldredge, Zachary and Foss-Feig, Michael and Childs, Andrew M. and Gorshkov, Alexey V.},
  journal = {Phys. Rev. X},
  volume = {9},
  issue = {3},
  pages = {031006},
  numpages = {22},
  year = {2019},
  month = {Jul},
  publisher = {American Physical Society},
  doi = {10.1103/PhysRevX.9.031006},
  url = {https://link.aps.org/doi/10.1103/PhysRevX.9.031006}
}

@article{kuwahara2020,
  title = {Strictly Linear Light Cones in Long-Range Interacting Systems of Arbitrary Dimensions},
  author = {Kuwahara, Tomotaka and Saito, Keiji},
  journal = {Phys. Rev. X},
  volume = {10},
  issue = {3},
  pages = {031010},
  numpages = {12},
  year = {2020},
  month = {Jul},
  publisher = {American Physical Society},
  doi = {10.1103/PhysRevX.10.031010},
  url = {https://link.aps.org/doi/10.1103/PhysRevX.10.031010}
}

@article{foss2015,
  title = {Nearly Linear Light Cones in Long-Range Interacting Quantum Systems},
  author = {Foss-Feig, Michael and Gong, Zhe-Xuan and Clark, Charles W. and Gorshkov, Alexey V.},
  journal = {Phys. Rev. Lett.},
  volume = {114},
  issue = {15},
  pages = {157201},
  numpages = {5},
  year = {2015},
  month = {Apr},
  publisher = {American Physical Society},
  doi = {10.1103/PhysRevLett.114.157201},
  url = {https://link.aps.org/doi/10.1103/PhysRevLett.114.157201}
}

@article{else2020,
  title = {Improved {Lieb-Robinson} bound for many-body {Hamiltonians} with power-law interactions},
  author = {Else, Dominic V. and Machado, Francisco and Nayak, Chetan and Yao, Norman Y.},
  journal = {Phys. Rev. A},
  volume = {101},
  issue = {2},
  pages = {022333},
  numpages = {13},
  year = {2020},
  month = {Feb},
  publisher = {American Physical Society},
  doi = {10.1103/PhysRevA.101.022333},
  url = {https://link.aps.org/doi/10.1103/PhysRevA.101.022333}
}

@article{tran2021,
  title = {{{Lieb-Robinson}} Light Cone for Power-Law Interactions},
  author = {Tran, Minh C. and Guo, Andrew Y. and Baldwin, Christopher L. and Ehrenberg, Adam and Gorshkov, Alexey V. and Lucas, Andrew},
  journal = {Phys. Rev. Lett.},
  volume = {127},
  issue = {16},
  pages = {160401},
  numpages = {6},
  year = {2021},
  month = {Oct},
  publisher = {American Physical Society},
  doi = {10.1103/PhysRevLett.127.160401},
  url = {https://link.aps.org/doi/10.1103/PhysRevLett.127.160401}
}

@article{eisert2013,
  title = {Breakdown of Quasilocality in Long-Range Quantum Lattice Models},
  author = {Eisert, Jens and van den Worm, Mauritz and Manmana, Salvatore R. and Kastner, Michael},
  journal = {Phys. Rev. Lett.},
  volume = {111},
  issue = {26},
  pages = {260401},
  numpages = {5},
  year = {2013},
  month = {Dec},
  publisher = {American Physical Society},
  doi = {10.1103/PhysRevLett.111.260401},
  url = {https://link.aps.org/doi/10.1103/PhysRevLett.111.260401}
}

@article{tran2021_2,
  title = {Optimal State Transfer and Entanglement Generation in Power-Law Interacting Systems},
  author = {Tran, Minh C. and Guo, Andrew Y. and Deshpande, Abhinav and Lucas, Andrew and Gorshkov, Alexey V.},
  journal = {Phys. Rev. X},
  volume = {11},
  issue = {3},
  pages = {031016},
  numpages = {9},
  year = {2021},
  month = {Jul},
  publisher = {American Physical Society},
  doi = {10.1103/PhysRevX.11.031016},
  url = {https://link.aps.org/doi/10.1103/PhysRevX.11.031016}
}

@article{hauke2013,
  title = {Spread of Correlations in Long-Range Interacting Quantum Systems},
  author = {Hauke, P. and Tagliacozzo, L.},
  journal = {Phys. Rev. Lett.},
  volume = {111},
  issue = {20},
  pages = {207202},
  numpages = {6},
  year = {2013},
  month = {Nov},
  publisher = {American Physical Society},
  doi = {10.1103/PhysRevLett.111.207202},
  url = {https://link.aps.org/doi/10.1103/PhysRevLett.111.207202}
}

@article{richerme2014,
  title = {Non-Local Propagation of Correlations in Quantum Systems with Long-Range Interactions},
  author = {Richerme, Philip and Gong, Zhe-Xuan and Lee, Aaron and Senko, Crystal and Smith, Jacob and {Foss-Feig}, Michael and Michalakis, Spyridon and Gorshkov, Alexey V. and Monroe, Christopher},
  year = 2014,
  month = jul,
  journal = {Nature},
  volume = {511},
  number = {7508},
  pages = {198--201},
  issn = {1476-4687},
  doi = {10.1038/nature13450}
}

@article{jurcevic2014,
  title = {Quasiparticle Engineering and Entanglement Propagation in a Quantum Many-Body System},
  author = {Jurcevic, P. and Lanyon, B. P. and Hauke, P. and Hempel, C. and Zoller, P. and Blatt, R. and Roos, C. F.},
  year = 2014,
  month = jul,
  journal = {Nature},
  volume = {511},
  number = {7508},
  pages = {202--205},
  issn = {1476-4687},
  doi = {10.1038/nature13461}
}

@article{huelga1997,
  title = {Improvement of Frequency Standards with Quantum Entanglement},
  author = {Huelga, S. F. and Macchiavello, C. and Pellizzari, T. and Ekert, A. K. and Plenio, M. B. and Cirac, J. I.},
  journal = {Phys. Rev. Lett.},
  volume = {79},
  issue = {20},
  pages = {3865--3868},
  numpages = {0},
  year = {1997},
  month = {Nov},
  publisher = {American Physical Society},
  doi = {10.1103/PhysRevLett.79.3865},
  url = {https://link.aps.org/doi/10.1103/PhysRevLett.79.3865}
}

@article{maccone2013,
  title = {Intuitive reason for the usefulness of entanglement in quantum metrology},
  author = {Maccone, Lorenzo},
  journal = {Phys. Rev. A},
  volume = {88},
  issue = {4},
  pages = {042109},
  numpages = {5},
  year = {2013},
  month = {Oct},
  publisher = {American Physical Society},
  doi = {10.1103/PhysRevA.88.042109},
  url = {https://link.aps.org/doi/10.1103/PhysRevA.88.042109}
}

@article{montenegro2025,
	author = {Victor Montenegro and Chiranjib Mukhopadhyay and Rozhin Yousefjani and Saubhik Sarkar and Utkarsh Mishra and Matteo G. A. Paris and Abolfazl Bayat},
	doi = {10.1016/j.physrep.2025.05.005},
	issn = {0370-1573},
	journal = {Phys. Rep.},
	pages = {1-62},
	title = {Review: Quantum metrology and sensing with many-body systems},
	url = {https://www.sciencedirect.com/science/article/pii/S0370157325001565},
	volume = {1134},
	year = {2025},
}

@article{ebadi2021,
  title = {Quantum Phases of Matter on a 256-Atom Programmable Quantum Simulator},
  author = {Ebadi, Sepehr and Wang, Tout T. and Levine, Harry and Keesling, Alexander and Semeghini, Giulia and Omran, Ahmed and Bluvstein, Dolev and Samajdar, Rhine and Pichler, Hannes and Ho, Wen Wei and Choi, Soonwon and Sachdev, Subir and Greiner, Markus and Vuleti{\'c}, Vladan and Lukin, Mikhail D.},
  year = 2021,
  month = jul,
  journal = {Nature},
  volume = {595},
  number = {7866},
  pages = {227--232},
  issn = {1476-4687},
  doi = {10.1038/s41586-021-03582-4}
}

@article{bluvstein2022,
  title = {A Quantum Processor Based on Coherent Transport of Entangled Atom Arrays},
  author = {Bluvstein, Dolev and Levine, Harry and Semeghini, Giulia and Wang, Tout T. and Ebadi, Sepehr and Kalinowski, Marcin and Keesling, Alexander and Maskara, Nishad and Pichler, Hannes and Greiner, Markus and Vuleti{\'c}, Vladan and Lukin, Mikhail D.},
  year = 2022,
  month = apr,
  journal = {Nature},
  volume = {604},
  number = {7906},
  pages = {451--456},
  issn = {1476-4687},
  doi = {10.1038/s41586-022-04592-6}
}

@article{lieb1972,
  title = {The Finite Group Velocity of Quantum Spin Systems},
  author = {Lieb, Elliott H. and Robinson, Derek W.},
  year = 1972,
  month = sep,
  journal = {Commun. Math. Phys.},
  volume = {28},
  number = {3},
  pages = {251--257},
  issn = {1432-0916},
  doi = {10.1007/BF01645779}
}

@article{chen2023,
  title = {Speed Limits and Locality in Many-Body Quantum Dynamics},
  author = {(Anthony) Chen, Chi-Fang and Lucas, Andrew and Yin, Chao},
  year = 2023,
  month = sep,
  journal = {Rep. Prog. Phys.},
  volume = {86},
  number = {11},
  pages = {116001},
  publisher = {IOP Publishing},
  issn = {0034-4885},
  doi = {10.1088/1361-6633/acfaae}
}

@article{yuan2015,
  title = {Optimal Feedback Scheme and Universal Time Scaling for {Hamiltonian} Parameter Estimation},
  author = {Yuan, Haidong and Fung, Chi-Hang Fred},
  journal = {Phys. Rev. Lett.},
  volume = {115},
  issue = {11},
  pages = {110401},
  numpages = {7},
  year = {2015},
  month = {Sep},
  publisher = {American Physical Society},
  doi = {10.1103/PhysRevLett.115.110401},
  url = {https://link.aps.org/doi/10.1103/PhysRevLett.115.110401}
}

@misc{chen2026,
      title={Bypassing the protection-sensitivity incompatibility in quantum-error-corrected metrology via asymmetric codes}, 
      author={Junjie Chen and Rui Luo and Zhenyu Du and Yuxuan Yan and You Zhou and Xiongfeng Ma},
      year={2026},
      eprint={2512.20426},
      archivePrefix={arXiv},
      primaryClass={quant-ph},
      url={https://arxiv.org/abs/2512.20426}, 
}

@article{zwierz2010,
  title = {General Optimality of the {{Heisenberg}} Limit for Quantum Metrology},
  author = {Zwierz, Marcin and P\'erez-Delgado, Carlos A. and Kok, Pieter},
  journal = {Phys. Rev. Lett.},
  volume = {105},
  issue = {18},
  pages = {180402},
  numpages = {4},
  year = {2010},
  month = {Oct},
  publisher = {American Physical Society},
  doi = {10.1103/PhysRevLett.105.180402},
  url = {https://link.aps.org/doi/10.1103/PhysRevLett.105.180402}
}

@article{zwierz2012,
  title = {Ultimate limits to quantum metrology and the meaning of the {{Heisenberg}} limit},
  author = {Zwierz, Marcin and P\'erez-Delgado, Carlos A. and Kok, Pieter},
  journal = {Phys. Rev. A},
  volume = {85},
  issue = {4},
  pages = {042112},
  numpages = {8},
  year = {2012},
  month = {Apr},
  publisher = {American Physical Society},
  doi = {10.1103/PhysRevA.85.042112},
  url = {https://link.aps.org/doi/10.1103/PhysRevA.85.042112}
}

@article{hines2023,
  title = {Spin Squeezing by {{Rydberg}} Dressing in an Array of Atomic Ensembles},
  author = {Hines, Jacob A. and Rajagopal, Shankari V. and Moreau, Gabriel L. and Wahrman, Michael D. and Lewis, Neomi A. and Markovi\ifmmode \acute{c}\else \'{c}\fi{}, Ognjen and Schleier-Smith, Monika},
  journal = {Phys. Rev. Lett.},
  volume = {131},
  issue = {6},
  pages = {063401},
  numpages = {7},
  year = {2023},
  month = {Aug},
  publisher = {American Physical Society},
  doi = {10.1103/PhysRevLett.131.063401},
  url = {https://link.aps.org/doi/10.1103/PhysRevLett.131.063401}
}

@article{honer2010,
  title = {Collective Many-Body Interaction in {{Rydberg}} Dressed Atoms},
  author = {Honer, Jens and Weimer, Hendrik and Pfau, Tilman and B\"uchler, Hans Peter},
  journal = {Phys. Rev. Lett.},
  volume = {105},
  issue = {16},
  pages = {160404},
  numpages = {4},
  year = {2010},
  month = {Oct},
  publisher = {American Physical Society},
  doi = {10.1103/PhysRevLett.105.160404},
  url = {https://link.aps.org/doi/10.1103/PhysRevLett.105.160404}
}

@article{zeiher2016,
  title = {Many-Body Interferometry of a {Rydberg}-dressed Spin Lattice},
  author = {Zeiher, Johannes and {van Bijnen}, Rick and Schau{\ss}, Peter and Hild, Sebastian and Choi, Jae-Yoon and Pohl, Thomas and Bloch, Immanuel and Gross, Christian},
  year = 2016,
  month = dec,
  journal = {Nat. Phys.},
  volume = {12},
  number = {12},
  pages = {1095--1099},
  issn = {1745-2481},
  doi = {10.1038/nphys3835},
}

@article{glaetzle2015,
  title = {Designing Frustrated Quantum Magnets with Laser-Dressed {{Rydberg}} Atoms},
  author = {Glaetzle, Alexander W. and Dalmonte, Marcello and Nath, Rejish and Gross, Christian and Bloch, Immanuel and Zoller, Peter},
  journal = {Phys. Rev. Lett.},
  volume = {114},
  issue = {17},
  pages = {173002},
  numpages = {5},
  year = {2015},
  month = {Apr},
  publisher = {American Physical Society},
  doi = {10.1103/PhysRevLett.114.173002},
  url = {https://link.aps.org/doi/10.1103/PhysRevLett.114.173002}
}

@article{fossfeig2013,
  author = {Foss-Feig, Michael and Hazzard, Kaden R. A. and Bollinger, John J. and Rey, Ana Maria and Clark, Charles W.},
  title = {Dynamical quantum correlations of {Ising} models on an arbitrary lattice and their resilience to decoherence},
  journal = {New J. Phys.},
  volume = {15},
  number = {11},
  pages = {113008},
  year = {2013},
  doi = {10.1088/1367-2630/15/11/113008}
}

@article{kockum2018,
  author = {Kockum, Anton Frisk and Johansson, G{\"o}ran and Nori, Franco},
  title = {Decoherence-Free Interaction between Giant Atoms in Waveguide Quantum Electrodynamics},
  journal = {Phys. Rev. Lett.},
  volume = {120},
  number = {14},
  pages = {140404},
  year = {2018},
  doi = {10.1103/PhysRevLett.120.140404}
}

@article{kannan2020,
  author = {Kannan, Bharath and Ruckriegel, Max and Campbell, Daniel and Kockum, Anton Frisk and Braum{\"u}ller, Jochen and Kim, David and Kjaergaard, Morten and Krantz, Philip and Melville, Alexander and Niedzielski, Bethany M. and Veps{\"a}l{\"a}inen, Antti and Winik, Roni and Yoder, Jonilyn and Nori, Franco and Orlando, Terry P. and Gustavsson, Simon and Oliver, William D.},
  title = {Waveguide quantum electrodynamics with superconducting artificial giant atoms},
  journal = {Nature},
  volume = {583},
  pages = {775--779},
  year = {2020},
  doi = {10.1038/s41586-020-2529-9}
}

\end{document}